\documentclass[aps,
		prd,
		reprint,
        superscriptaddress,
        longbibliography,
		  nofootinbib,
		floatfix,
		notitlepage,
        onecolumn
		]{revtex4-1}
\pdfoutput=1

\usepackage{upgreek}
\usepackage{tikz-feynman}

\usepackage{amsmath}
\usepackage{amssymb}
\usepackage{slashed}
\usepackage{color}
\usepackage{hyperref}

\usepackage{bm}

\newcommand{\ud}{{\mathrm{d}}}
\hfuzz=\maxdimen \tolerance=10000
\vfuzz=\maxdimen \tolerance=10000
\newcommand{\LCperp}{{\scriptscriptstyle \perp}}
\newcommand{\be}{\begin{equation}}
\newcommand{\ee}{\end{equation}}
\newcommand{\bi}{\begin{enumerate}}
\newcommand{\ei}{\end{enumerate}}

\DeclareFontEncoding{LGR}{}{}
\DeclareSymbolFont{sfitgreek}{LGR}{cmss}{m}{it}
\DeclareMathSymbol{\sfpi}{\mathord}{sfitgreek}{`p}

\begin{document}

\title{Radiation reaction in locally-constant, locally-monochromatic, locally-local and locally-general fields}

\author{Greger Torgrimsson}
\email{greger.torgrimsson@umu.se}
\affiliation{Department of Physics, Ume{\aa} University, SE-901 87 Ume{\aa}, Sweden}

\begin{abstract}
We study quantum radiation reaction experienced by high-energy electrons passing through a pulsed plane wave background field $F_{\mu\nu}(t+z)$. Most existing methods are based on a locally-constant-field (LCF) approximation, where the plane wave is approximated as a constant-crossed field during each photon emission. A few methods are based on different types of locally-monochromatic-field (LMF) approximations, where the plane wave is approximated as monochromatic during each photon emission. We show how to combine these ideas into a locally-local approximation, and how to go beyond these approximations and consider general plane waves, with the only assumption being that the pulse length and intensity should be large enough that the dominant contribution to higher orders in $\alpha$ is still given by incoherent products of $\mathcal{O}(\alpha)$ building blocks.    
\end{abstract}

\maketitle

\section{Introduction}

The standard approach for studying the interaction between high-energy particles and high-intensity background fields (often laser fields) is to model the background as a locally-constant plane wave~\cite{DiPiazza:2011tq,Gonoskov:2021hwf,Fedotov:2022ely}. There are good reasons for this locally-constant-field (LCF) approximation. The small fine-structure constant $\alpha\approx1/137$ that multiplies each photon-emission probability can be compensated for by increasing the background intensity, which is quantified by the classical nonlinearity parameter $a_0=eE/(\omega m)$. If $a_0$ is large enough then $\alpha a_0$ need not be small, which consequently means that quantum effects that would otherwise be suppressed by powers of $\alpha$ are no longer small. But $a_0\gg1$ also means that the field varies slowly and can therefore be approximated as locally constant. Thus, $a_0\gg1$ makes higher orders important, but also easier to calculate.

However, factors of $\alpha$ can also be compensated for by increasing the pulse length, $\mathcal{T}$, or number of cycles, $N$. Large $\mathcal{T}$ or $N$ can also make the effective coupling constant $\alpha\mathcal{T}$ or $\alpha N$ $\mathcal{O}(1)$ or larger. Unlike the case $a_0\gg1$, however, simply having a large $\mathcal{T}$ does not lead to an existing approximation scheme. In particular, there is no direct analogue of the approximations involving Airy functions that arise for $a_0\gg1$. But if one in addition to assuming $\mathcal{T}\gg1$ also assumes that the field has regular oscillations (to be made precise below), then one can use a locally-monochromatic-field (LMF) approximation, which can be expressed in terms of Bessel functions.

While both the LCF and the LMF approximations are well motivated, there are other regimes where the effective coupling constant $\alpha a_0\mathcal{T}$ is not small, so that higher orders in $\alpha$ must be taken into account, but neither approximation applies. This happens when $a_0$ is not sufficiently large for the LCF approximation to be valid and the field lacks the regular oscillatory structure required for the LMF approximation. Here, we show how to deal with this more general case.

A first step towards going beyond the LCF approximation is to expand the probabilities in powers of $1/a_0\ll1$ and include terms beyond the leading order. This idea has been used by several authors for different applications~\cite{Baier:1988dp,Chen:1988ec,Dinu:2017uoj,Ilderton:2018nws,DiPiazza:2018bfu}. This approach has the advantage that the next-to-leading order can still be expressed in terms of Airy functions, keeping the calculations relatively simple. However, this approach still requires $a_0$ to be sufficiently large.  

Our approach is instead based on the formalism developed in~\cite{Torgrimsson:2021wcj,Torgrimsson:2021zob,Torgrimsson:2022ndq,Torgrimsson:2023rqo,Torgrimsson:2024xyo}. It involves integrodifferential equations that are mathematically similar to the kinetic equations~\cite{Shen:1972gy,Sokolov:2010am,Elkina:2010up,Neitz:2013qba,Neitz:2014hla,Ridgers:2017nmd,Niel:2018aii,Seipt:2023bcw,Blackburn:2023dey,Shekhanov:2026mdd} commonly used to study radiation reaction (RR). An important difference, however, is that our equations allow each moment of the electron momentum distribution to be calculated separately. In other words, there is no infinite hierarchy of moment equations and no need for a closure approximation. For example, calculating the third moment requires solving only an equation for the third moment, without having to calculate any other moments. This feature turns out to be particularly useful for going beyond the LCF and LMF approximations.

Our integrodifferential equations have also been derived directly from QED for the single-electron momentum distribution, rather than using kinetic arguments applied to many-particle distributions. One consequence is the transparent inclusion of all loop effects, which contribute to the same order in the incoherent-product approximation as real photon emissions~\cite{Torgrimsson:2020gws}. In our equations, this manifests itself through a strong-field-QED Mueller matrix ${\bf M}_L$ describing the loop contribution, which should be included alongside the corresponding Mueller matrix for real photon emissions, ${\bf M}_C$. The most general expressions for ${\bf M}_C$, derived in~\cite{Dinu:2019pau}, and ${\bf M}_L$, derived in~\cite{Torgrimsson:2020gws}, apply to general plane waves. They therefore provide the starting point for the development of our methods for going beyond the LCF and LMF approximations.  

Because of the mathematical similarity with standard kinetic equations, several of the ideas considered here will likely also be useful for kinetic equations too. Indeed, \cite{Seipt:2023bcw} has already included some of the ${\bf M}_L$ results from~\cite{Torgrimsson:2020gws} into kinetic equations that then includes the electron spin, which was previously not included. Moreover, we are also interested in studying similar effects. For example, we will see that the skewness of the electron distribution changes sign as a function of the coupling constant or pulse length, which is basically the same effect as what was recently observed in~\cite{Shekhanov:2026mdd}.   

In addition to developing methods for going beyond the LCF and LMF approximations, we present efficient numerical methods for solving our integro-differential equations. These methods are useful not only in the more general regimes considered here, but also within the LCF and LMF regimes, where they allow large parameter spaces to be explored efficiently.  

We use units with $c=\hbar=m_e=1$.

\section{Mueller-matrix and resummation approaches}

We begin with a short introduction to the formalism developed in~\cite{Torgrimsson:2021wcj,Torgrimsson:2021zob,Torgrimsson:2022ndq,Torgrimsson:2023rqo,Torgrimsson:2024xyo}. In those papers it was pointed out that this formalism can be used to go beyond the usual LCF approximation, but the only demonstration of that was some applications to monochromatic plane waves with circular polarization and a constant envelope. Here we will work out the steps needed to realize the potential of going beyond LCF.  

\subsection{Definition of moments and distributions}

The electron spin can be represented by a Stokes vector,
\be
{\bf N}=(1,{\bf n}) \qquad 0<{\bf n}^2<1 \;,
\ee
where ${\bf n}$ specifies the spin direction, while $|{\bf n}|$ characterizes the degree of polarization (${\bf n}=0$ for an unpolarized electron).
The final electron distribution can be expressed in terms of a Mueller matrix ${\bf M}$ acting between the initial and final Stokes vectors, ${\bf N}_{\rm in}$ and ${\bf N}_{\rm out}$. We have one ${\bf M}$ for the moments of this distribution and another ${\bf M}$ for the cumulative distribution function, 
\be
\begin{split}
\langle kp_{\rm out}^m\rangle&=\frac{1}{2}{\bf N}_{\rm in}\cdot{\bf M}(m)\cdot{\bf N}_{\rm out} \\
P(>kp_{\rm out})&=\frac{1}{2}{\bf N}_{\rm in}\cdot{\bf M}(kp_{\rm out})\cdot{\bf N}_{\rm out} \;.
\end{split}
\ee
The spectrum can be obtained by differentiating the cumulative distribution,
\be
{\bf S}=-\frac{\partial{\bf M}}{\partial kp_{\rm out}} \;.
\ee
Since the cumulative distribution and the spectrum are related in this simple way, we will refer to the cumulative distribution as the spectrum when there is no risk of confusion.

If the spectrum ${\bf M}(kp_{\rm out})$ has already been computed, then one can obtain the moments ${\bf M}(m)$ from
\be\label{spectrum2moments}
{\bf M}(m)=\int_0^\infty\ud kp_{\rm out}kp_{\rm out}^m{\bf S}=m\int_0^\infty\!\ud kp_{\rm out}kp_{\rm out}^{m-1}{\bf M}(kp_{\rm out})\to m\int_0^{kp_{\rm in}}\!\ud kp_{\rm out}kp_{\rm out}^{m-1}{\bf M}(kp_{\rm out}) \;,
\ee
where the last step follows from the assumption that the initial wave packet is sharply peaked.

The inverse problem, namely reconstructing the spectrum ${\bf M}(kp_{\rm out})$ from the moments ${\bf M}(m)$, is more nontrivial. Two approaches were proposed in~\cite{Torgrimsson:2024xyo}: the principle of maximum entropy, or related methods, which reconstructs the spectrum from a finite number of moments ${\bf M}(m)$; and a Mellin-transform approach, in which $m$ is treated as a continuous complex variable.
If the only way to compute ${\bf M}(m)$ were to first determine ${\bf M}(kp_{\rm out})$ and then perform the integral in~\eqref{spectrum2moments}, the inverse problem would be of limited practical relevance. However, as we show in the next section, ${\bf M}(m)$ can be computed directly, without first determining ${\bf M}(kp_{\rm out})$. Moreover, this direct approach is considerably faster than computing the full spectrum ${\bf M}(kp_{\rm out})$.      

\subsection{Equations for moments: resum before compute}

The moments ${\bf M}(m)$ can be obtained from an integrodifferential equation~\cite{Torgrimsson:2021wcj,Torgrimsson:2023rqo},
\be\label{dM_resum_first}
\partial_\phi{\bf M}(kp_{\rm in},m,\phi)=-\int_0^1\ud q\Big({\bf M}_L(q,\phi)\cdot{\bf M}(kp_{\rm in},m,\phi)
+ {\bf M}_C(q,\phi)\cdot{\bf M}([1-q]kp_{\rm in},m,\phi)\Big) \;,
\ee
with the ``initial'' condition specified in the asymptotic future,
\be
{\bf M}(kp_{\rm in},m,\infty)=kp_{\rm in}^m{\bf 1}_{4\times4} \;.
\ee
The desired result is then obtained by evolving the equation backwards in time and evaluating the solution in the asymptotic past,
\be
{\bf M}(kp_{\rm in},m)={\bf M}(kp_{\rm in},m,-\infty) \;.
\ee

The matrices ${\bf M}_L$ and ${\bf M}_C$ describe the spin dependence of the probabilities for scattering without emission and for nonlinear Compton scattering, respectively. The former arises from the interference between the zeroth-order amplitude and the first-order loop amplitude. Both ${\bf M}_L$ and ${\bf M}_C$ are $\mathcal{O}(\alpha)$, while ${\bf M}$ includes contributions to all orders in $\alpha$. This resummation is possible because we consider regimes in which the dominant higher-order contributions arise from incoherent products of the $\mathcal{O}(\alpha)$ building blocks ${\bf M}_L$ and ${\bf M}_C$.
The backward-in-time formulation follows directly from the physical question being addressed: what is the probability that the electron is observed in a certain final state? 

For numerical calculations, it is convenient to remove the potentially small factor $kp_{\rm in}^m$ by introducing a rescaled Mueller matrix ${\bf W}$,
\be
{\bf M}(kp_{\rm in},m)=kp_{\rm in}^m{\bf W}(kp_{\rm in},m) \;.
\ee
This introduces an explicit dependence on the moment $m$ in the equation of motion,
\be\label{WmEq}
\partial_\phi{\bf W}(kp_{\rm in},m,\phi)=-\int_0^1\ud q\Big({\bf M}_L(q,\phi)\cdot{\bf W}(kp_{\rm in},m,\phi)
+ (1-q)^m{\bf M}_C(q,\phi)\cdot{\bf W}([1-q]kp_{\rm in},m,\phi)\Big) \;,
\ee
while removing the dependence on $m$ from the boundary condition,
\be
{\bf W}(kp_{\rm in},m,\infty)={\bf 1}_{4\times4} 
\qquad
{\bf W}(kp_{\rm in},m)={\bf W}(kp_{\rm in},m,-\infty) \;.
\ee

\subsection{Equations for moments: compute before resum}

Eq.~\eqref{WmEq} was obtained by resumming the (Furry-picture) $\alpha$ expansion, under the assumption that the dominant contribution comes from the incoherent products of $\mathcal{O}(\alpha)$ building blocks (${\bf M}_L$ and ${\bf M}_C$). Instead of resumming this expansion before solving the equation, we can first compute the individual orders in $\alpha$ and resum them afterwards. Expanding ${\bf W}$ as
\be\label{W_alpha_expansion}
{\bf W}=\sum_{n=0}^\infty{\bf W}_n \qquad {\bf W}_n\propto\alpha^n \;,
\ee
gives the recursive equation
\be\label{WmEqn}
\partial_\phi{\bf W}_n(kp_{\rm in},m,\phi)=-\int_0^1\ud q\Big({\bf M}_L(q,\phi)\cdot{\bf W}_{n-1}(kp_{\rm in},m,\phi)
+ (1-q)^m{\bf M}_C(q,\phi)\cdot{\bf W}_{n-1}([1-q]kp_{\rm in},m,\phi)\Big) \;,
\ee
which determines the $\mathcal{O}(\alpha^n)$ contribution from the $\mathcal{O}(\alpha^{n-1})$ contribution. The boundary conditions are
\be
{\bf W}_0(kp_{\rm in},m,\infty)={\bf 1}_{4\times4}
\qquad
{\bf W}_{n>0}(kp_{\rm in},m,\infty)=0
\qquad
{\bf W}_n(kp_{\rm in},m)={\bf W}_n(kp_{\rm in},m,-\infty) \;.
\ee

At first sight, this might seem like a step backwards: instead of solving a single equation~\eqref{WmEq}, we now have to solve $n_{\rm max}$ instances of~\eqref{WmEqn} to obtain ${\bf W}_n$ for $n=1,2,...,n_{\rm max}$, followed by a resummation of the resulting series. In practice, however, we find that the series converges rapidly for the examples considered, typically with good precision already obtained using fewer than ten terms, i.e.\ $n_{\rm max}<10$. Moreover, the computational cost of obtaining and resumming these terms should be compared not with the cost of finding a single solution of~\eqref{WmEq}, but with solving~\eqref{WmEq} on a grid of $a_0$ or $\mathcal{T}$ values, as is required to obtain the corresponding parameter dependence in the resum-before-compute approach. 

In the LCF regime we have ${\bf M}_{L,C}=a_0\hat{\bf M}_{L,C}(\chi)$, so when working with $(a_0,\chi)$ rather than $(a_0,b_0)$ as independent parameters, $a_0$ drops out from~\eqref{WmEqn} when absorbing $a_0$ into the effective expansion parameter
\be
T=\alpha a_0 \qquad {\bf W}=\sum_{n=0}^\infty T^n\hat{\bf W}_n\;.
\ee
We can therefore solve for $\hat{\bf W}n$ without specifying a particular value of $a_0$.  
The integration of~\eqref{WmEqn} gives a truncated series,
\be\label{Wtruncated}
{\bf W}_{\rm truncated}=\sum_{n=0}^{n_{\rm max}} T^n\hat{\bf W}_n \;.
\ee
There are many possible methods for resumming a truncated series,  $f_t(x)=\sum_{n=0}^{n_{\rm max}}c_nx^n$.
The appropriate method depends on what additional information is available beyond the coefficients $c_n$. For example, if the large-order behaviour is known to be $c_n\sim n!$, one might use a Borel-Padé resummation. Or, if the leading behaviour of $f(x)$ for $x\gg1$ is known, one can use a class of special functions that reproduce both the small-$x$ and large-$x$ behaviour. 

For the series~\eqref{Wtruncated}, we find that Padé approximants provide a simple and effective resummation,
\be\label{Wpade}
{\bf W}_\text{Pad\'e}=\frac{A_0+A_1T+\dots+A_nT^n}{1+B_1T+\dots+B_mT^m} \;,
\ee
where $m$ and $n$ are integers to be chosen, and the coefficients $A_i$ and $B_i$ are determined by demanding that
\be\label{WPade}
{\bf W}_\text{Pad\'e}={\bf W}_\text{truncated}+\mathcal{O}(T^{n_{\rm max}+1}) \;.
\ee
Each component of the $4\times4$ matrix ${\bf W}$ is considered separately in~\eqref{Wpade}. For $(1,{\bf 0})\cdot{\bf W}\cdot(1,{\bf 0})$ we expect~\cite{Torgrimsson:2021wcj} a $1/T$ decay at large $T$, so then it is natural to choose $m=n+1$. Thus, after computing the first $n_{\rm max}$ orders in $\alpha$ and resumming them as~\eqref{WPade}, the result is an analytical function of $T$. In contrast, in the resum-before-compute approach, the dependence on $T$ is obtained only by solving~\eqref{WmEq} separately on a grid of $T$ values.

\subsection{Equation for moments: double expansion}

We are interested in a regime where quantum effects are important but where pair production can be neglected, so $\chi$ is relatively small. This naturally raises the question of whether a low-energy expansion can be used. We have found that the leading-order approximation is often insufficient unless $\chi$ is very small. To obtain higher orders, we use the double expansion introduced in~\cite{Torgrimsson:2021wcj,Torgrimsson:2024xyo},
\be\label{double_expansion_sum}
{\bf W}(m)=\sum_{n=0}^\infty\sum_{k=0}^\infty T_0^n\chi_{\rm in}^k{\bf W}_{n,k}
\qquad
T_0=\chi_{\rm in}a_0\alpha \;.
\ee
Although $T_0$ is proportional to $\chi_{\rm in}$, it is a classical parameter. The classical limit is therefore obtained by retaining only the terms with $k=0$,
\be\label{W_classical}
{\bf W}_{\rm clas.}(m,\phi)=\sum_{n=0}^\infty T_0^n{\bf W}_{n,0}={\bf 1}\left(1+\frac{2}{3}T_0\int_\phi^\infty\ud\sigma\, F^2(\sigma)\right)^{-m}
\qquad
F=|{\bf a}'/a_0| \;.
\ee
Thus, the coefficients ${\bf W}_{n,0}$ give the geometric expansion of the classical result~\cite{piazza2008exact}.

Since the coefficients ${\bf W}_{n,k}$ are independent of $\chi_{\rm in}$, the $q$ integral is independent of ${\bf W}_{n,k}$. Consequently, ${\bf W}_{n,k}$ is determined by an ordinary differential equation rather than an integrodifferential equation,
\be\label{double_expansion_ODE}
\partial_\phi{\bf W}_{n+1,k}(\phi)=\sum_{l=0}^k\tilde{\bf J}_l(m+n+k-l,\phi)\cdot{\bf W}_{n,k-l}(\phi) 
\qquad
{\bf W}_{n,k}(\infty)={\bf 1}_{4\times4}\delta_{n,0}\delta_{k,0}
\;,
\ee
where $\tilde{J}_k$ is defined from the following $\chi_{\rm in}$ expansion
\be
T_0\sum_{k=0}^\infty\tilde{\bf J}_k(m,\phi)=-\int_0^1\ud q\left({\bf M}_L+(1-q)^m{\bf M}_C\right) \;.
\ee

This approach is particularly convenient in the LCF limit, where
\be
\tilde{\bf J}_k(m,\phi)=F^{2+k}(\phi){\bf J}_k(m) \;,
\ee
and the ${\bf J}_k(m)$ are field-independent numbers. 

The $T_0\propto\alpha$ expansion can be resummed using Padé approximants, as in~\eqref{Wpade}. In contrast, the $\chi_{\rm in}$ expansion is divergent and can be resummed using a Borel transform. However, for sufficiently small $\chi_{\rm in}$, there is a regime in which the leading- or next-to-leading-order approximation is insufficient, while resummation of the $\chi_{\rm in}$ expansion is not yet necessary. We consider this regime below.

\subsection{Equation for the spectrum}

The cumulative distribution function can be obtained from an integrodifferential equation~\cite{Torgrimsson:2023rqo} similar to the equation for the moments in~\eqref{dM_resum_first},
\be\label{dMspectrum}
\partial_\phi{\bf M}(kp_{\rm in},kp_{\rm out},\phi)=-\int_0^{kp_{\rm in}}\frac{\ud kp}{kp_{\rm in}}\Big({\bf M}_L(kp,\phi)\cdot{\bf M}(kp_{\rm in},kp_{\rm out},\phi)+\theta(kp-kp_{\rm out}){\bf M}_C(kp,\phi)\cdot{\bf M}(kp,kp_{\rm out},\phi)\Big)
\ee
and
\be\label{M_spectrum_condition}
{\bf M}(kp_{\rm in},kp_{\rm out},\infty)={\bf 1}_{4\times4}\theta(kp_{\rm in}-kp_{\rm out})
\qquad
{\bf M}(kp_{\rm in},kp_{\rm out})={\bf M}(kp_{\rm in},kp_{\rm out},-\infty) \;.
\ee

The step function in~\eqref{M_spectrum_condition} restricts the physical domain to the triangular region $0<kp_{\rm out}<kp_{\rm in}<kp_{\rm max}$. For numerical calculations, it is more convenient to introduce the variable $x$ through $kp_{\rm out}=(1-x)kp_{\rm in}$, which maps the triangular domain onto the rectangular domain $0<kp_{\rm in}<kp_{\rm max}$ and $0<x<1$. The price for this simplification is that both momentum arguments in the Compton term become dependent on the integration variable, 
\be\label{dMspectrum_x}
\partial_\phi{\bf M}=-\int_0^1{\rm d}q\left[{\bf M}_L\cdot{\bf M}(kp_{\rm in},x)+\theta(x-q){\bf M}_C\cdot{\bf M}\left([1-q]kp_{\rm in},\frac{x-q}{1-q}\right)\right] \;.
\ee

\subsection{Numerical implementation}

We solve the integrodifferential equations~\eqref{WmEq}, \eqref{WmEqn}, and~\eqref{dMspectrum} on a GPU using JAX~\cite{jax2018github}. We discretize the momentum dependence on a grid with $N_{\rm in}$ points, so that ${\bf W}(kp_{\rm in},m,\phi)$ is represented by a $(N_{\rm in},4,4)$ array at a given value of $\phi$ and for a fixed $m$. Equation~\eqref{WmEq} can then be treated as an ordinary differential equation and solved using e.g. a Runge-Kutta method with adaptive step size. Within JAX, this can be implemented using Diffrax~\cite{kidger2021on}. Since a $(N_{\rm in},4,4)$ array requires relatively little memory, we can solve~\eqref{WmEq} for multiple cases simultaneously, e.g. for different values of $a_0$. Thus, the GPU acceleration can be exploited both for the individual solves and for evaluating multiple cases in parallel. This makes the method particularly well suited to exploring large parameter spaces of the background field. 

For the compute-before-resum approach~\eqref{WmEqn} we can make full use of the GPU by computing all the $n_{\rm max}$ orders in $\alpha$ in parallel by storing $({\bf W}_1,\dots,{\bf W}_{n_{\rm max}})$ as a $(n_{\rm max},N_{\rm in},4,4)$ array. Since we typically only need $n_{\rm max}\lesssim10$, these arrays remain small, allowing us to solve multiple cases in parallel using this approach as well.

For the cumulative function, ${\bf M}(kp_{\rm in},kp_{\rm out})$, we have $(N_{\rm in},N_{\rm out},4,4)$ arrays. Since we typically have $N_{\rm in}\gg n_{\rm max}$, the cumulative distribution requires substantially larger arrays, which helps to explain why the moments can be computed more efficiently.

The results presented in this paper can be reproduced using the Jupyter notebooks that will be made available at~\cite{GTGitHub}.



\section{Locally constant fields}

In the LCF approximation, $a_0\gg1$, we have~\cite{Torgrimsson:2020gws}   
\be\label{MCL_LCF}
\begin{split}
{\bf M}_C^{\rm LCF}&=\frac{\alpha}{kp_{\rm in}}\left(-\left[\text{Ai}_1+\kappa\frac{\text{Ai}'}{\xi}\right]{\bf e}_0{\bf e}_0
-\left[(\kappa-1)\text{Ai}_1+\kappa\frac{\text{Ai}'}{\xi}\right]\hat{\bf k}\hat{\bf k}
-\left[\text{Ai}_1+2\frac{\text{Ai}'}{\xi}\right]{\bf 1}_\LCperp 
+\frac{\text{Ai}}{\sqrt{\xi}}\left[\frac{q}{s}{\bf e}_0\hat{\bf B}+q\hat{\bf B}{\bf e}_0\right]\right) \\
{\bf M}_L^{\rm LCF}&=\frac{\alpha}{kp_{\rm in}}\left(\left[\text{Ai}_1+\kappa\frac{\text{Ai}'}{\xi}\right]{\bf 1}_4
-q\frac{\text{Ai}}{\sqrt{\xi}}\left[{\bf e}_0\hat{\bf B}+\hat{\bf B}{\bf e}_0\right]
+q\frac{\text{Gi}}{\sqrt{\xi}}\left[\hat{\bf k}\hat{\bf E}-\hat{\bf E}\hat{\bf k}\right]\right) \;,
\end{split}
\ee
where the momentum dependent quantities are given by
\be\label{momentum_combinations}
s=1-q
\qquad
r=\frac{1}{s}-1
\qquad
\kappa=\frac{1}{s}+s \;,
\ee
and $\text{Gi}$ is the Scorer function,
\be
\frac{\text{Ai}(\xi)+i\text{Gi}(\xi)}{\sqrt{\xi}}=\int_0^\infty\frac{\ud\tau}{\pi}\exp\left\{i\xi^{3/2}\left(\tau+\frac{\tau^3}{3}\right)\right\} 
\qquad
\text{Ai}_1(\xi)=\int_\xi^\infty\ud t\,\text{Ai}(t)\;.
\ee
The argument of all the Airy functions in~\eqref{MCL_LCF} is
\be
\xi=\left(\frac{r}{\chi(\varphi)}\right)^{2/3} \qquad \chi(\varphi)=|{\bf a}'(\varphi)|kp_{\rm in} \;.
\ee
$\hat{\bf E}$ and $\hat{\bf B}$ give the directions of the electric and magnetic fields, and $\hat{\bf k}=(0,0,1)$ the propagation direction,
\be
\hat{\bf E}(\varphi)=\frac{{\bf a}'(\varphi)}{|{\bf a}'(\varphi)|}
\qquad
\hat{\bf B}(\varphi)=\hat{\bf E}(\varphi)\times\hat{\bf k} \;.
\ee
In~\eqref{MCL_LCF} we have $\hat{\bf E}_{4D}=(0,\hat{\bf E}_{3D})$ and $\hat{\bf B}_{4D}=(0,\hat{\bf B}_{3D})$. By similarly making $\hat{\bf k}$ 4D by prepending a trivial ${\bf e}_0$ component, we have
\be
{\bf 1}_4=\begin{pmatrix}
    1&0&0&0 \\ 0&1&0&0 \\ 0&0&1&0 \\ 0&0&0&1
\end{pmatrix}
\qquad
{\bf 1}_\LCperp=\begin{pmatrix}
    0&0&0&0 \\ 0&1&0&0 \\ 0&0&1&0 \\ 0&0&0&0
\end{pmatrix}
\qquad
\hat{\bf k}\hat{\bf k}=\begin{pmatrix}
    0&0&0&0 \\ 0&0&0&0 \\ 0&0&0&0 \\ 0&0&0&1 
\end{pmatrix}
\;.
\ee
It should hopefully be clear from the context whether we mean 3D or 4D matrices.

As an example, we consider a linearly polarised, pulsed plane wave given by
\be\label{a_field}
a'(\phi) = a_0 \sin\phi \cos^2\!\left( \frac{\phi}{2 N} \right) 
\qquad
-N\pi<\phi<N\pi \;.
\ee

\begin{figure}
    \centering
    \includegraphics[width=0.7\linewidth]{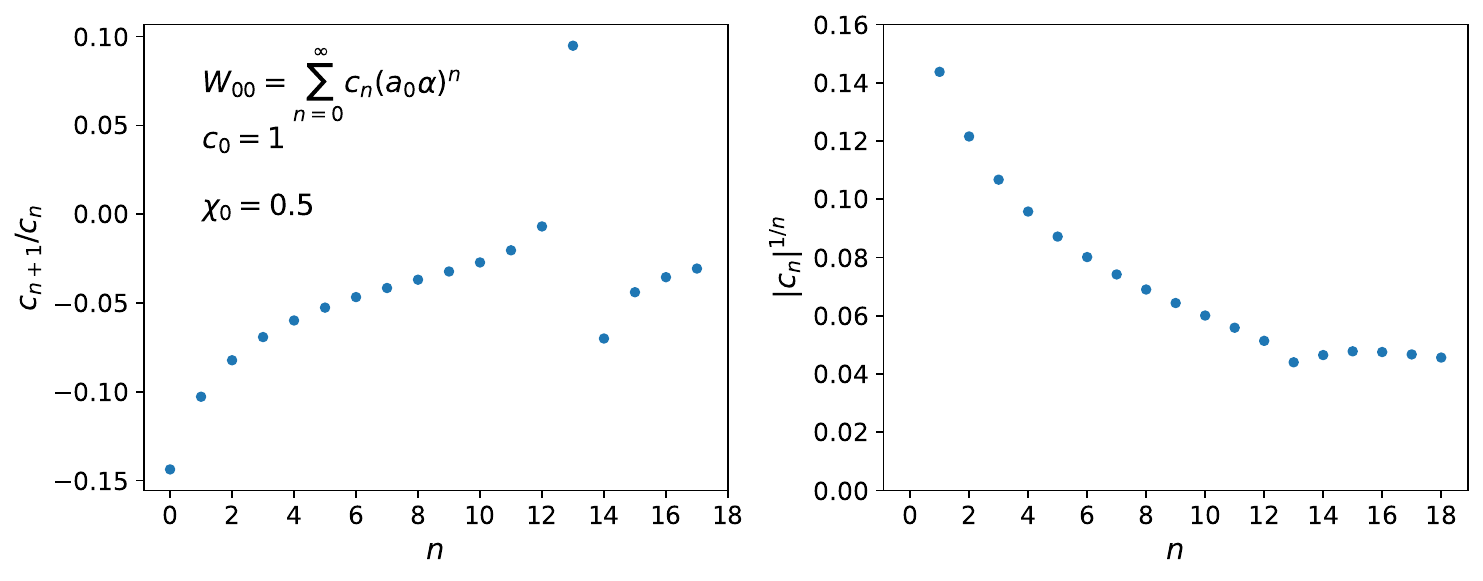}
    \caption{Coefficients in the $\alpha$ expansion~\eqref{W_alpha_expansion} for the field in~\eqref{a_field} in the LCF regime with $N=1$ and $\chi_{\rm in}=0.5$. In this regime and with $\chi_{\rm in}$ viewed as an independent parameter, the coefficients in this expansion do not depend on $a_0$.}
    \label{fig:alpha_coefficients_LCF_05}
\end{figure}

\begin{figure}
    \centering
    \includegraphics[width=\linewidth]{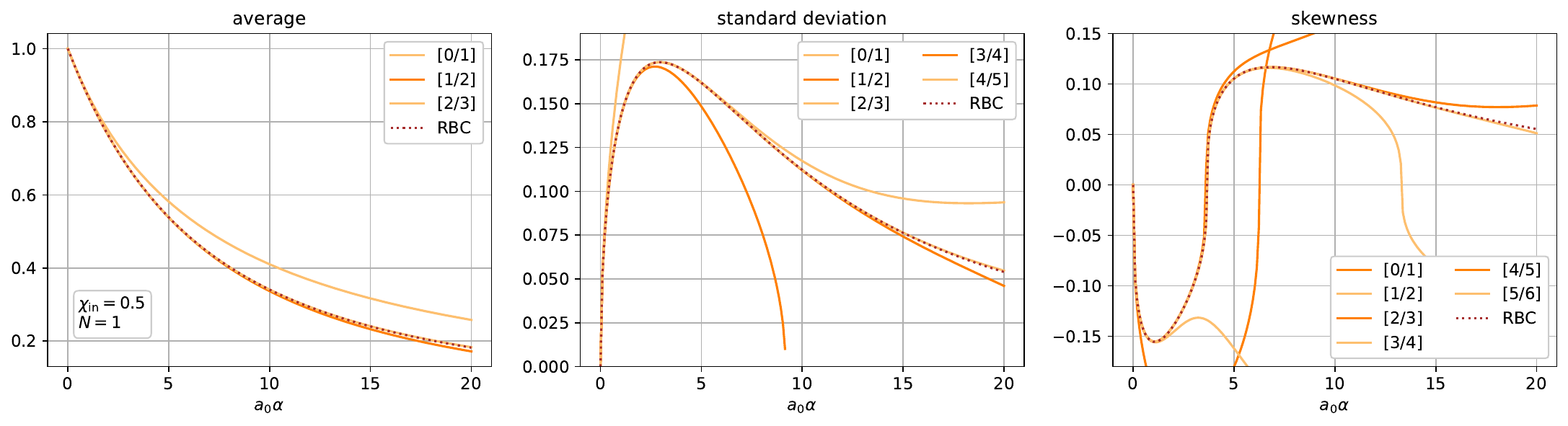} \\
    \includegraphics[width=\linewidth]{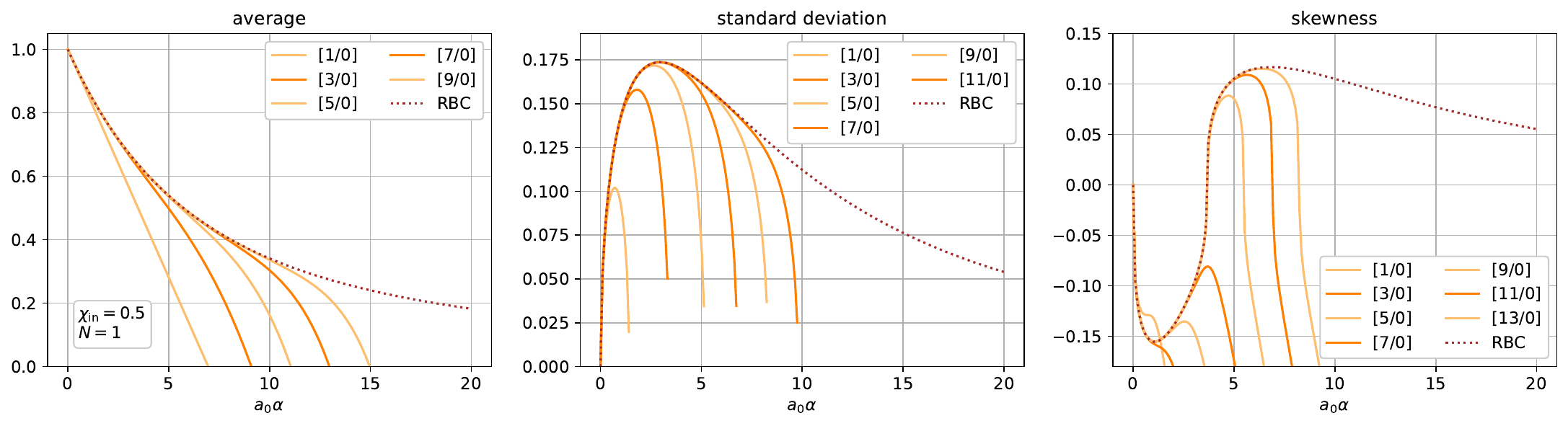} \\
    \includegraphics[width=\linewidth]{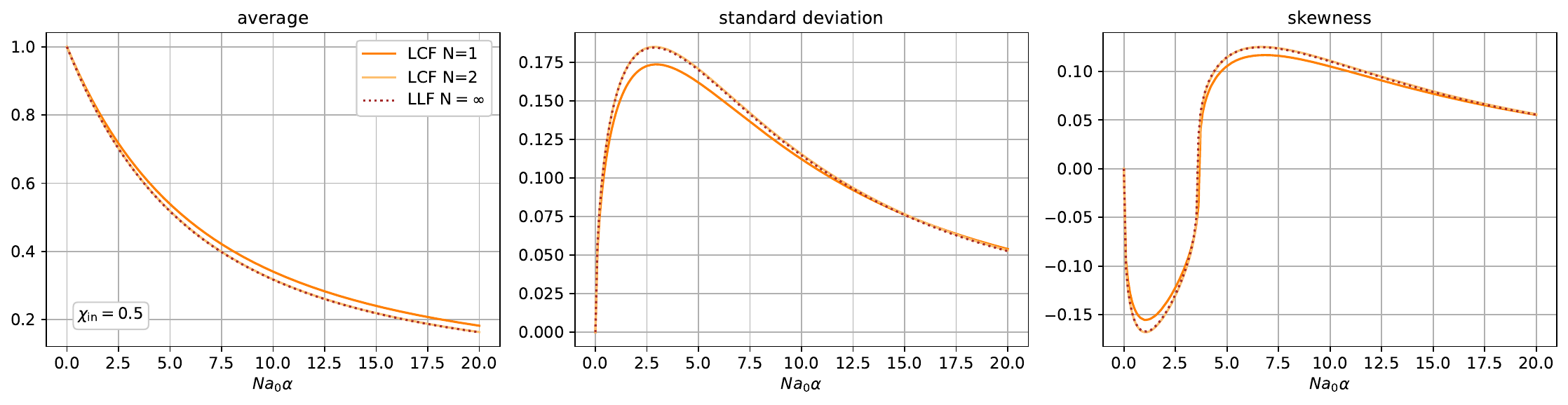} \\
    \includegraphics[width=\linewidth]{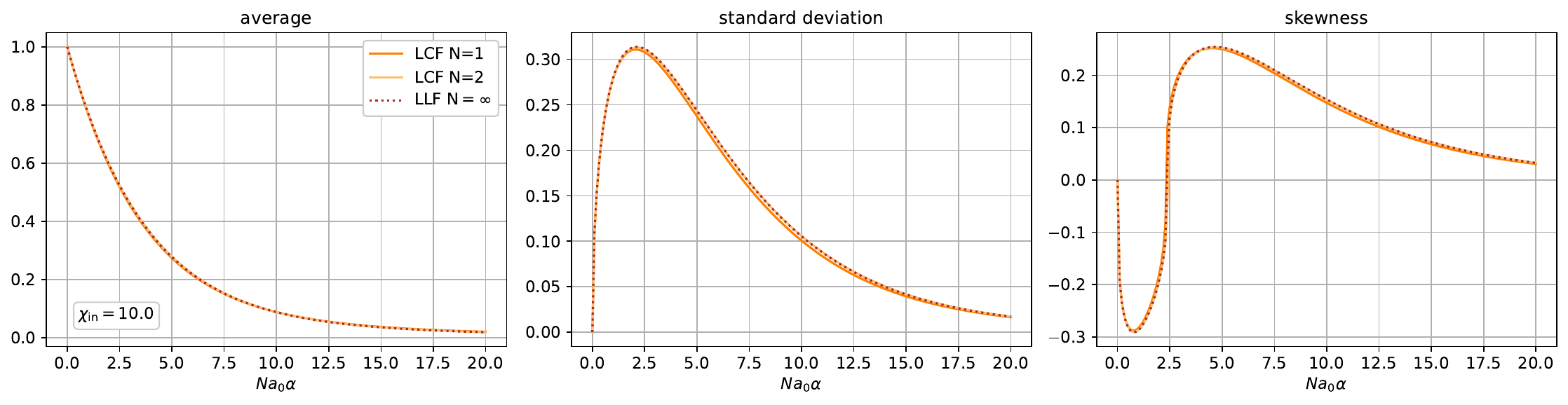}
    \caption{A comparison of the first three moments~\eqref{ave_dev_ske} computed using the resum-before-compute (RBC) approach~\eqref{WmEq} with the compute-before-resum approach~\eqref{WmEqn}, for the field in~\eqref{a_field}. $[n/m]$ indicates the order of the Pad\'e approximant in~\eqref{Wpade}. The $[n/0]$ lines show the polynomial results obtained by truncating the $\alpha$ expansion at order $n$ and not performing any resummation. All lines are for unpolarized initial and final states, $(1,{\bf 0})\cdot{\bf W}\cdot(1,{\bf 0})$, and the moments are normalized as in~\eqref{ave_dev_ske}.
    The first two rows have been obtained with the LCF approximation. LLF in the third row corresponds to the locally-constant-locally-monochromatic-field approximation presented in Sec.~\ref{LLF_section}, which gives the leading order in $a_0,N\gg1$ with $T=Na_0\alpha$ treated as independent of $N$.}
    \label{fig:ave_dev_ske_chi=05}
\end{figure}

Fig.~\ref{fig:alpha_coefficients_LCF_05} shows the coefficients in the $\alpha$ expansion obtained using~\eqref{WmEqn}. In the classical limit, the result agrees with the solution to the Landau-Lifshitz~\eqref{W_classical},
which gives a geometric series with alternating signs,
\be
c_n^{\rm clas.}=(-x)^n \qquad x=\frac{2}{3}\chi_{\rm in}\int\ud\phi[a'(\phi)/a_0]^2 \;.
\ee
The coefficients $c_n$ in Fig.~\ref{fig:alpha_coefficients_LCF_05}, for $\chi_{\rm in}=0.5$, are clearly more complicated. Nevertheless, one might expect the $c_n$'s to simplify for $n\gg1$. Up to $n<10$, the $c_n$'s initially appear to approach a limit in which $c_{n+1}/c_n$ tends to a negative constant, but this behaviour changes around $n=13$. Such behaviour is not unexpected in light of the results for a constant field in~\cite{Torgrimsson:2021wcj}. A comparison with similar plots in~\cite{Basar:2021gyi}, but for a very different problem, suggests a possible large-order behaviour of the form $c_n\propto\cos(\Omega n+\Delta)$. Determining the precise large-order behaviour could help identify optimal resummation functions. However, this information is not required for the Padé resummation~\eqref{Wpade}, and in all the examples considered here we find that the Padé approximants converge rapidly. Note that a direct sum of the computed $\alpha$ orders do not share this rapid convergence, as can be seen in Fig.~\ref{fig:ave_dev_ske_chi=05}, so a resummation is needed.  

\begin{figure}
    \centering
    \includegraphics[width=\linewidth]{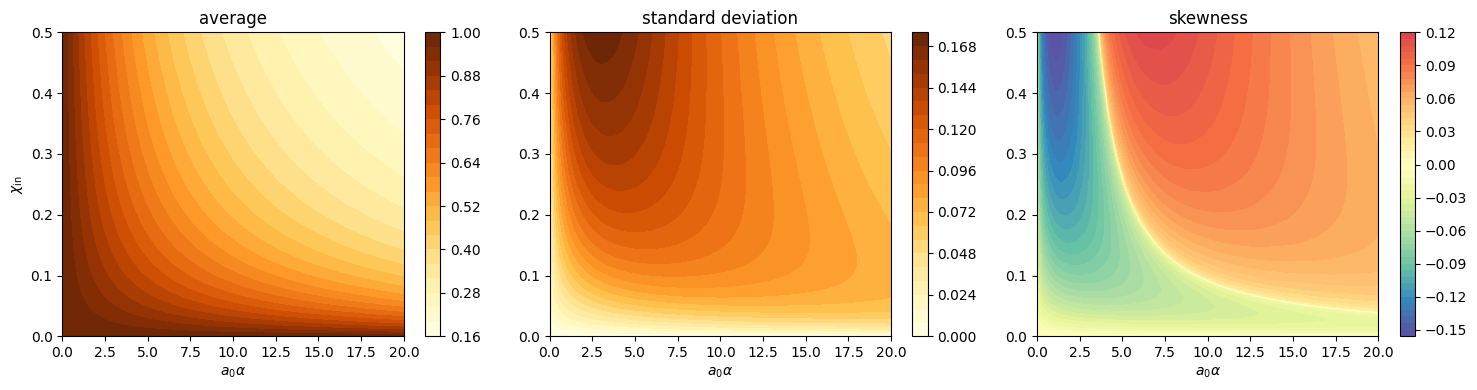} \\
    \includegraphics[width=\linewidth]{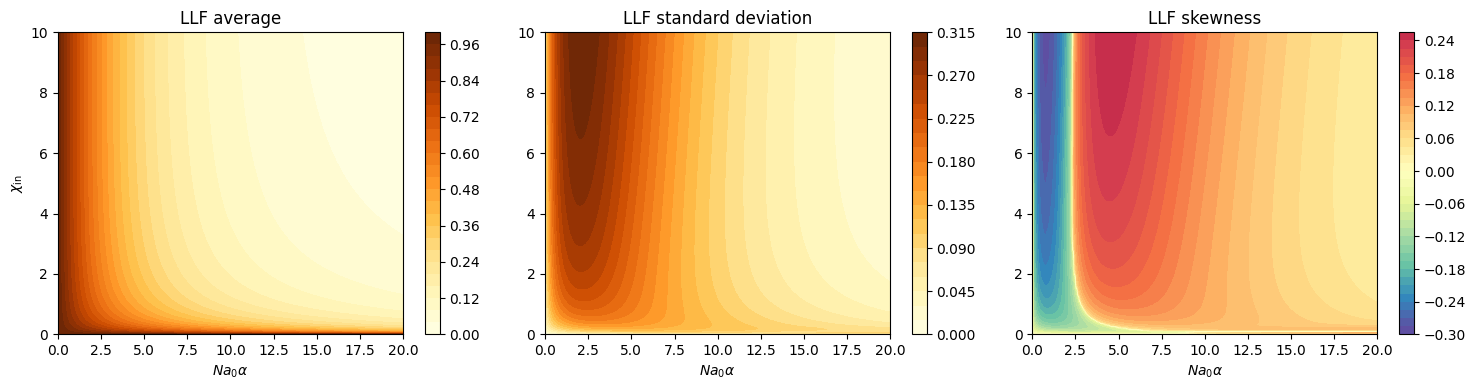}
    \caption{The methods used to obtain the results in Fig.~\ref{fig:ave_dev_ske_chi=05} for $\chi_{\rm in}=0.5$ or $\chi_{\rm in}=10$ give as a byproduct the corresponding results for $0<\chi_{\rm in}<0.5$ or $0<\chi_{\rm in}<10$, which are shown in the plots here. The first row has been obtained with the LCF approximation, and the second row with the LLF approximation.}
    \label{fig:contour_05_ave_dev_ske}
\end{figure}

Figs.~\ref{fig:ave_dev_ske_chi=05} and~\ref{fig:contour_05_ave_dev_ske} show the first three moments in the form\footnote{The usual definition of skewness would correspond to $(W_3-3W_1W_2+2W_1^3)/(W_2-W_1^2)^{3/2}$.}
\be\label{ave_dev_ske}
\begin{split}
\text{average}&=W_1 \\
\text{standard deviation}&=\sqrt{W_2-W_1^2} \\
\text{skewness}&=\text{sign}(s)|s|^{1/3} \qquad
s=W_3-3W_1W_2+2W_1^3 \;,
\end{split}
\ee
where $W_m$ is the component of the Mueller matrix corresponding to unpolarized initial and final spins,
\be
W_m=(1,{\bf 0})\cdot{\bf W}(m)\cdot(1,{\bf 0})=\frac{\langle kp_{\rm out}^m\rangle}{kp_{\rm in}^m} \;.
\ee

The Padé approximants converge very rapidly for the average. Constructing a $[n/m]$ approximant requires $1+n+m$ coefficients. Since the zeroth-order coefficient is trivial, $c_0=1$ in this case, only $n+m$ nontrivial coefficients are required. For the average, we obtain a good approximation already with a $[1/2]$ approximant, i.e. using only the first three orders in the $\alpha$ expansion. The average is, however, an observable that remains relatively close to its classical limit. In contrast, the standard deviation and skewness are purely quantum effects, since both vanish identically in the classical limit. For these moments, we find that higher orders are needed to achieve convergence at $a_0\alpha=20$. This does not pose a significant computational cost, since the required orders can be computed in seconds. Larger values of $a_0\alpha$ may require additional orders, but $a_0\alpha=20$ already corresponds to a rather large value of $a_0$ from an experimental perspective.   

The usefulness of the Padé resummation approach was demonstrated previously for constant and monochromatic fields in~\cite{Torgrimsson:2021wcj,Torgrimsson:2021zob}. Here we find that it remains efficient for non-constant fields. In combination with the GPU-accelerated implementation, the required computation times are of order seconds. This efficiency is partly due to the fact that the moments can be computed directly, without first computing the full spectrum.

\begin{figure}
    \centering
    \includegraphics[width=\linewidth]{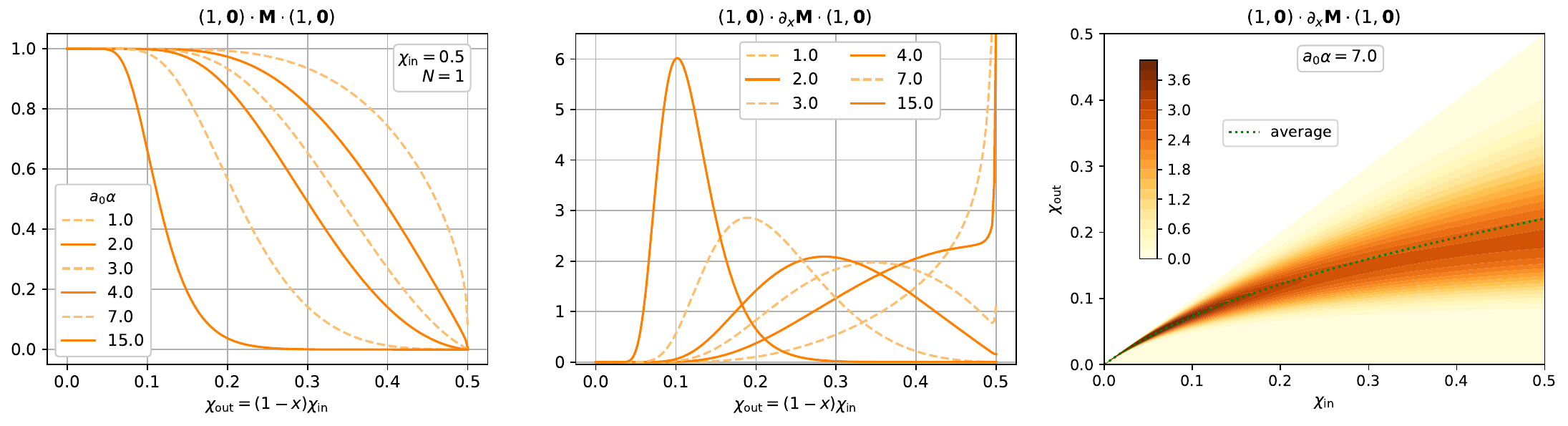}
    \caption{The cumulative function ${\bf M}(\chi_{\rm out})$ is obtained by solving~\eqref{dMspectrum_x}. In obtaining the first two plots we have computed ${\bf M}(\chi_{\rm in},{\chi_{\rm out}})$ with $0<\chi_{\rm out}<\chi_{\rm in}<\chi_{\rm max}$, so the plots only show a cross section of the result, with $\chi_{\rm in}=\chi_{\rm max}=0.5$. The full momentum dependence is shown in the third plot for $a_0\alpha=7$.}
    \label{fig:spectrum_N=1_chi_max=05}
\end{figure}

Having scanned the parameter space by studying the moments, we can turn to a more detailed investigation of the shape of the spectrum. Fig.~\ref{fig:spectrum_N=1_chi_max=05} shows the spectrum at different values of $a_0\alpha$. The step function in the initial condition in~\eqref{M_spectrum_condition} for the cumulative function ${\bf M}(kp_{\rm out})$ gives a delta function for its derivative, ${\bf S}=-\partial{\bf M}/\partial kp_{\rm out}$. However, neither the step function nor any delta function enter in~\eqref{dMspectrum_x}. The delta function is avoided by working with ${\bf M}(kp_{\rm out})$ instead of ${\bf S}(kp_{\rm out})$, and the step function is avoided by using $x$ instead of $kp_{\rm out}$. ${\bf S}(kp_{\rm out})$ is obtained by differentiating the numerical solution of~\eqref{dMspectrum_x}. For smaller values of $a_0\alpha$, we observe a very sharp peak near $kp_{\rm out}=kp_{\rm in}$. This is expected: when radiation reaction is weak, the spectrum differs only slightly, in the longitudinal direction $kp_{\rm out}$, from its zeroth-order form $\partial\theta(kp_{\rm out}-kp_{\rm in})/\partial kp_{\rm out}$. As $a_0\alpha$ increases, this sharp peak broadens and eventually disappears, leaving a skewed Gaussian-like spectrum.           

\begin{figure}
    \centering
    \includegraphics[width=\linewidth]{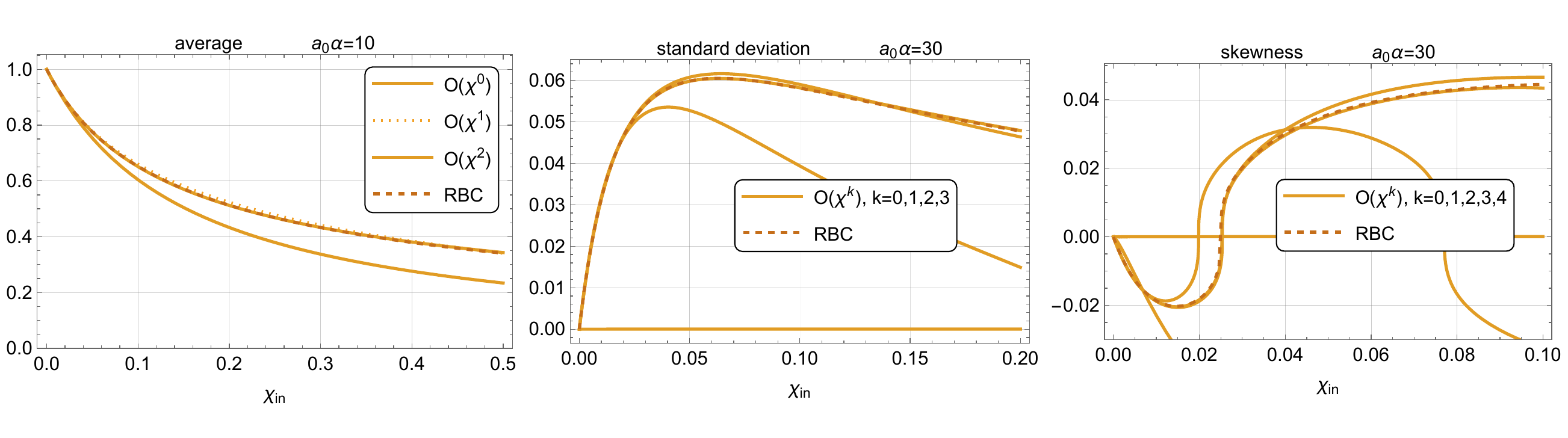}
    \caption{The RBC lines have been obtained by solving~\eqref{WmEq}. The $\mathcal{O}(\chi^k)$ lines have been obtained with the double-expansion approach, where~\eqref{double_expansion_ODE} is solved for $0\leq n\leq n_{\rm max}\lesssim20$ and $0\leq k\leq4$, the truncated $\alpha$ expansion, $\sum_{n=0}^{n_{\rm max}}T_0^n...$, is Pad\'e resummed, but the $\chi_{\rm in}$ expansion is not resummed, so e.g. the $\mathcal{O}(\chi^4)$ lines are given by $\sum_{k=0}^4\chi_{\rm in}^k...$.}
    \label{fig:double_expansion}
\end{figure}

In the classical limit, the spectrum ${\bf S}$ would be a delta-function-like peak centered at the momentum predicted by the Landau-Lifshitz equation. Thus, the finite width of our spectra is already a quantum effect. To quantify the importance of quantum effects more precisely, we compare the exact moments obtained from~\eqref{WmEq} with the low-energy expansion~\eqref{double_expansion_sum}, truncated at different values of $k_{\rm max}$. Fig.~\ref{fig:double_expansion} shows that the average can be well approximated using only the leading-order (LO) quantum correction, $k_{\rm max}=1$, even when $\chi$ is not particularly small. For the standard deviation and skewness, the zeroth-order, classical contribution vanishes. We find, however, that more than the leading quantum correction is generally required unless $\chi$ is very small. This is particularly clear for the skewness: the LO approximation breaks down already at $\chi\sim0.01$ and even predicts the wrong sign for $\chi\gtrsim0.025$. Including the first three or four orders, however, gives good agreement up to $\chi\sim0.1$. Thus, the leading quantum correction is often insufficient unless $\chi$ is very small, while including the first few orders can provide good accuracy without requiring a resummation of the divergent $\chi$ expansion.     

\section{Locally monochromatic fields}\label{LMF section}

\begin{figure}
    \centering
    \includegraphics[width=\linewidth]{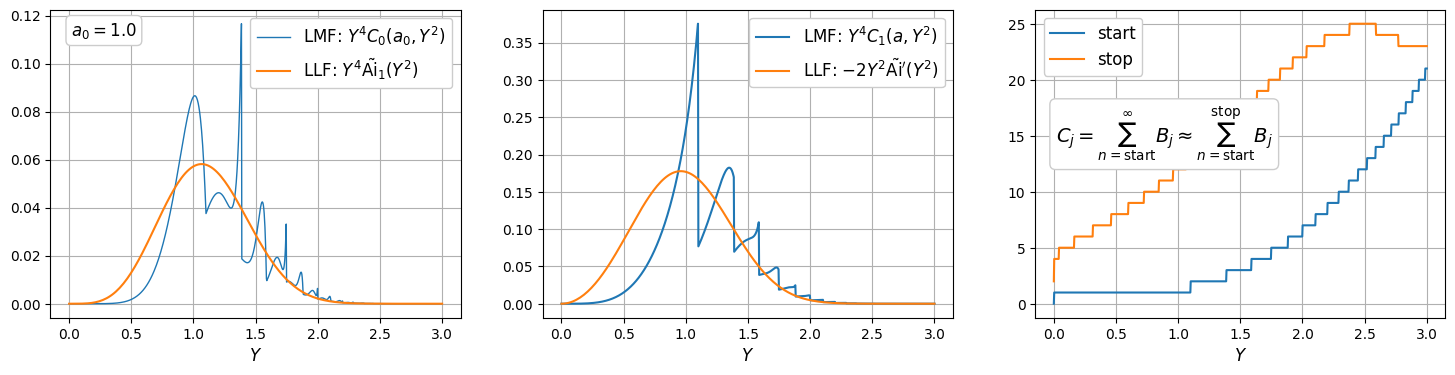}\\
    \includegraphics[width=\linewidth]{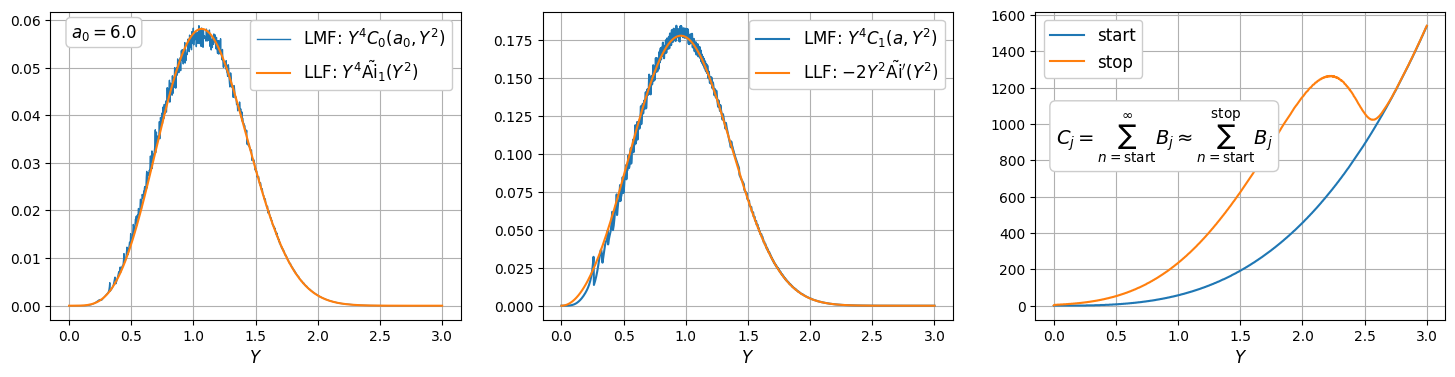}
    \caption{A comparison of the generalizes-Bessel-function sums in~\eqref{C_01_def} and their LLF approximation.}
    \label{fig:C_LMF_vs_LLF}
\end{figure}

Next we turn to locally-monochromatic fields with linear polarization,
\be
{\bf a}(\phi)={\bf e}_x a_0\sin(\phi)h\left(\frac{\phi}{\mathcal{T}}\right) \;,
\ee
where $h(u)$ is some $\mathcal{O}(1)$ envelope function. There are different versions and treatments of LMF approximations~\cite{Fedotov:2022ely,Narozhnyi:1996qf,Seipt:2010ya,Dinu:2013hsd,Krajewska:2012eb,Heinzl:2020ynb}. The LMF expressions we derive here give the leading order in the $1/\mathcal{T}\ll1$ expansion~\cite{Torgrimsson:2020gws}. We have previously derived and used the LMF approximations of ${\bf M}_{L,C}$ for circularly polarized fields in~\cite{Torgrimsson:2020gws,Torgrimsson:2021zob}.
We derive the LMF approximations for linearly polarized fields in Appendix~\ref{derivation of LMF MC}. We find
\be\label{MCL_LMF}
\begin{split}
{\bf M}_C^{\rm LMF}&=\frac{\mathcal{T}\alpha}{kp_{\rm in}}\left(-C_0[{\bf e}_0{\bf e}_0+(\kappa-1)\hat{\bf k}\hat{\bf k}+{\bf 1}_\LCperp]+C_1\left[\frac{\kappa}{2}({\bf e}_0{\bf e}_0+\hat{\bf k}\hat{\bf k})+{\bf 1}_\LCperp\right]\right) \\
{\bf M}_L^{\rm LMF}&=\frac{\mathcal{T}\alpha}{kp_{\rm in}}\left(-C_0+C_1\frac{\kappa}{2}\right)(-{\bf 1}_4) \;,
\end{split}
\ee
where the momentum combinations $r$ and $\kappa$ are again given by~\eqref{momentum_combinations},
\be\label{C_01_def}
C_0(a,\xi)=\sum_{n=1}^\infty\theta(\rho)B_0
\qquad
C_1(a,\xi)=\sum_{n=1}^\infty\theta(\rho)B_1 \;,
\ee
where the step function $\theta(\rho)$ gives a lower limit to the sum, $n\geq n_{\rm min}$,
\be
a=a_0h(u) 
\qquad
\xi=\left(\frac{r}{a kp_{\rm in}}\right)^{2/3}
\qquad
\rho=4R a^2\left(n-\left[1+\frac{a^2}{2}\right]R\right)
\qquad
R=\frac{r}{2kp_{\rm in}}
\ee
and
\be\label{B0B1_0}
B_0=\int_{-\pi/2}^{\pi/2}\frac{\ud\nu}{\pi}A_0^2(n,\alpha,\beta)
\qquad
B_1=a^2\int_{-\pi/2}^{\pi/2}\frac{\ud\nu}{\pi}(A_1^2-A_0A_2) 
\qquad
\alpha(n)=\sqrt{\rho(n)}\cos\nu
\qquad
\beta=\frac{Ra^2}{4} \;.
\ee
For arbitrary values of $(n,\alpha,\beta)$, $A_m$ are given by
\be\label{AmIntegral}
A_m(n,\alpha,\beta)=\int_{-\pi}^\pi\frac{\ud\phi}{2\pi}\cos^m(\phi)\cos\left[\alpha\sin(\phi)-\beta\sin(2\phi)-n\phi\right] 
\ee
or equivalently by sums over ordinary Bessel functions
\be\label{AmBessel}
\begin{split}
A_0(n,\alpha,\beta)&=\sum_{k=-\infty}^\infty J_{n+2k}(\alpha)J_k(\beta)\\
A_1(n,\alpha,\beta)&=\frac{1}{2}(A_0[n-1,\alpha,\beta]+A_0[n+1,\alpha,\beta])\\
A_2(n,\alpha,\beta)&=\frac{1}{4}(A_0[n-2,\alpha,\beta]+2A_0[n,\alpha,\beta]+A_0[n+2,\alpha,\beta]) \;.
\end{split}
\ee
These $A_m$, often referred to as generalized Bessel functions, were introduced already in the first papers on $\mathcal{O}(\alpha)$ processes in monochromatic fields~\cite{Reiss:1962nhe,Nikishov:1964zza,Ritus:1985vta} and their properties have been studied in~\cite{Ritus:1985vta,2009PhRvE..79b6707L}. 
The ${\bf e}_0{\bf e}_0$ component of ${\bf M}_C$, which gives Compton scattering summed over the spins, agrees with the result in~\cite{Nikishov:1964zza,Ritus:1985vta}.

Because of the step functions in~\eqref{C_01_def}, $C_{0,1}$ are discontinuous functions of the momentum integration variable $q$, as can be seen in Fig.~\ref{fig:C_LMF_vs_LLF}. We can avoid integrating over these step functions by interchanging the order of the harmonic sum and the momentum integral,
\be\label{q_int_before_n_sum}
\int_0^1\ud q\dots C = \sum_n\int\ud q\dots B_n \;.
\ee
Each term in the sum over $n$ then has a smooth momentum integrand without step functions. Therefore, we make interpolation tables not of $C_{0,1}$ but instead of $B_{0,1}(n)$, for $n_{\rm min}\leq n\leq n_{\rm max}$, where $n_{\rm max}$ is chosen large enough based on some error tolerances. Fig.~\ref{fig:C_LMF_vs_LLF} shows that for $a_0=1$ we need $n_{\rm max}=\mathcal{O}(20)$. For larger $a_0$, $n_{\rm max}$ quickly becomes very large, suggesting that we turn to a different approach, which we will come back to. 

The $\phi$ and $\nu$ integrands are periodic, which means that we can perform these integrals with the trapezoidal rule and obtain an exponential convergence. Since the integrands are even, we can reduce the integration intervals to $0<\phi<\pi$ and $0<\nu<\pi/2$. But then we have to remember that the integrands are not periodic over those reduced intervals, so to keep the exponential convergence of the trapezoidal rule for periodic integrands, we distribute the grid points as
\be
\phi_j = \frac{\pi}{N_\phi}(j+1/2) \qquad j=0,\dots,N_\phi-1
\qquad
\nu_j = \frac{\pi}{2N_\nu}(j+1/2) \qquad j=0,\dots,N_\nu-1 \;.
\ee
Without the $+1/2$ shift, the start and end points would have to be treated with different weights. While the $\phi$ integral can also be performed using the Bessel-function sums in~\eqref{AmBessel}, the trapezoidal approach converges quickly (i.e. $N_\phi$ and $N_\nu$ do not have to be particularly large), is easy to implement on a GPU using JAX, and gives us more control over error tolerances, which is especially important for larger values of $a_0$.  

With~\eqref{q_int_before_n_sum} we avoid a discontinuous $q$ integrand. But the step functions then translates into an integration limit that depend on the harmonic order $n$. As the photon momentum goes from $q=0$ to $q=1$, we have $0<R<\infty$, but because of $\theta(\rho)$, there is a maximum value of $R$, which translates into a maximum value of $\beta$
\be\label{Rmax}
R_{\rm max}=n\left(1+\frac{a^2}{2}\right)^{-1}
\qquad\to\qquad
\beta_{\rm max}=\frac{na^2}{4}\left(1+\frac{a^2}{2}\right)^{-1}<\frac{n}{2} \;.
\ee
We explain in Appendix~\ref{num eval of LMF} one change of variables that allows us to remove the $n$ dependence of the integration limits and which transforms the relevant domain of $B_{0,1}$ into a rectangle, which makes it easier to construct interpolation tables for $B_{0,1}$. 

\begin{figure}
    \centering
    \includegraphics[width=\linewidth]{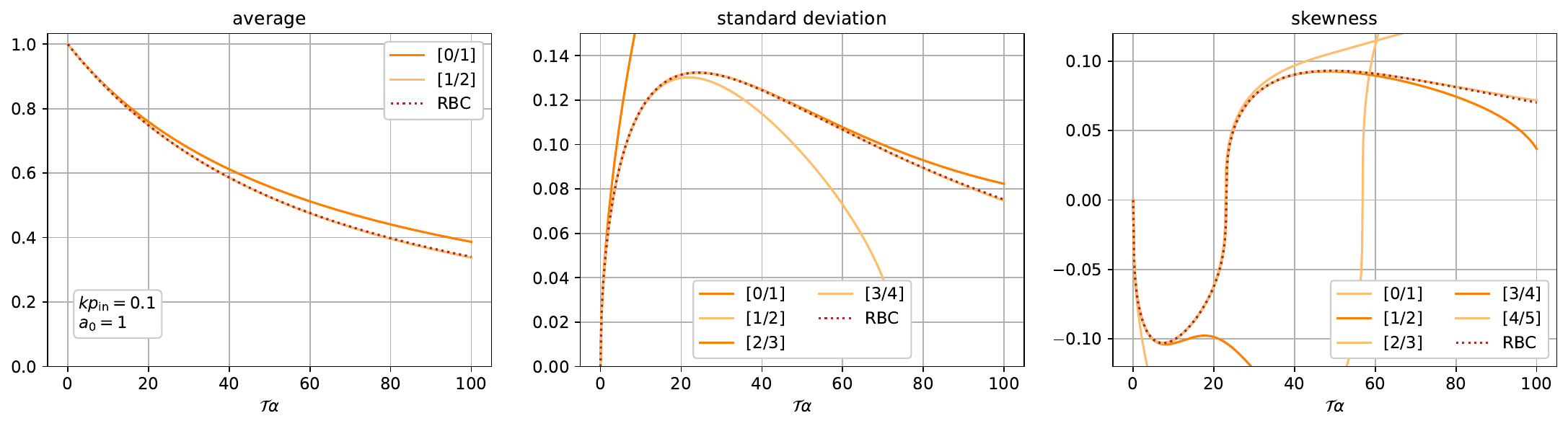}\\
    \includegraphics[width=\linewidth]{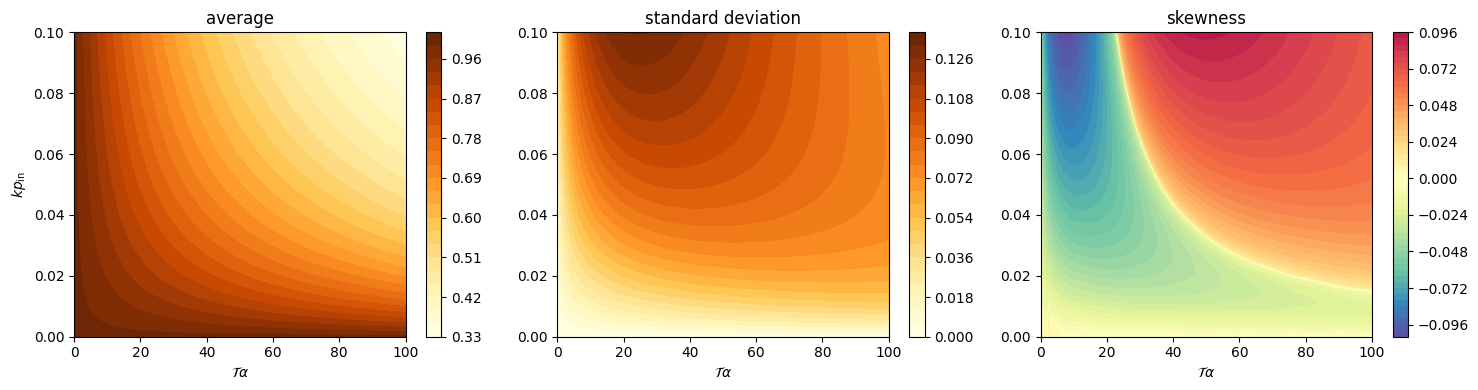}
    \caption{Moments for the field in~\eqref{a_field_LMF} with $a_0=1$, $\mathcal{T}=N\pi$ and $kp_{\rm in}=0.1$ obtained with the LMF approximation.}
    \label{fig:LMF_ave_dev_ske}
\end{figure}

As an example, we consider again a linearly polarised, pulsed plane wave, but this time we specify $a(\phi)$ rather than $a'(\phi)$ to have the following shape
\be\label{a_field_LMF}
a(\phi) = a_0 \sin\phi \cos^2\!\left( \frac{\phi}{2 N} \right) 
\qquad
-N\pi<\phi<N\pi \;.
\ee
The LMF moments are shown in Fig.~\ref{fig:LMF_ave_dev_ske}. Although both the regime and the field are different, these LMF moments look qualitatively similar to the LCF moments in Fig.~\ref{fig:ave_dev_ske_chi=05}.

\begin{figure}
    \centering
    \includegraphics[width=0.4\linewidth]{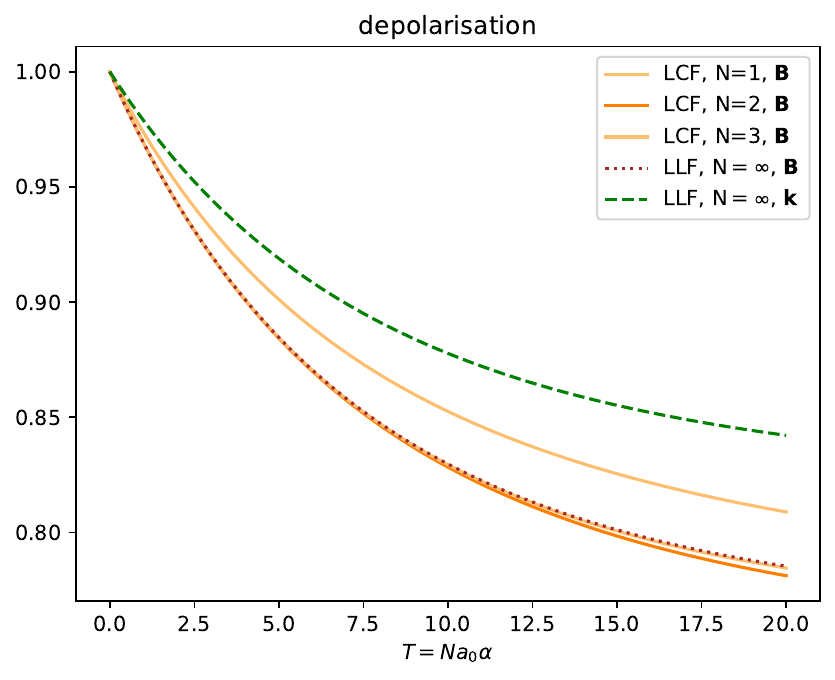}
    \caption{The degree of depolarisation for an electron with spin parallel to the magnetic field ${\bf B}$ or in the longitudinal direction ${\bf k}$, i.e. $\hat{\bf B}\cdot{\bf M}(m=0,\chi_{\rm in}=0.5)\cdot\hat{\bf B}$ or $\hat{\bf k}\cdot{\bf M}\cdot\hat{\bf k}$. If the electron is initially $100\%$ polarised along ${\bf B}$, then final state is only $\approx79\%$ polarised for $T=20$.} \label{fig:LCF_vs_LLF_depolarisation}
\end{figure}

\section{Locally local fields}\label{LLF_section}

Consider again a linearly polarised field
\be
{\bf a}(\phi)={\bf e}_x a_0\sin(\phi)h\left(\frac{\phi}{\mathcal{T}}\right) \;,
\ee
where $h(u)$ is an arbitrary envelope function; e.g. $h(u)=\cos^2(u/2)$ with $-\pi<u<\pi$. 
We can use the LCF approximation if $a_0\gg1$, and the LMF approximation if $\mathcal{T}\gg1$. If both $a_0\gg1$ and $\mathcal{T}\gg1$ we can combine these two approximations into a locally-local-field (LLF) approximation.  

The easiest way to derive the LLF approximation is to start with the LCF results~\eqref{MCL_LCF}.
In the $\mathcal{T}\gg1$ limit, the terms with $\hat{\bf E}$ and $\hat{\bf B}$ average out. For the remaining, diagonal terms we first note that ${\bf M}_{C,L}^{\rm LCF}$ only depend on $\varphi$ via $\chi(\varphi)=a_0 kp_{\rm in}|\cos(\varphi)|h(\varphi/\mathcal{T})$. The integrodifferential equations therefore involve integrals over $\varphi$ that can be approximated as
\be\label{LLF_int_1}
\begin{split}
&\int\ud\varphi\, f\left(|\cos(\varphi)|h\left[\frac{\varphi}{\mathcal{T}}\right]\right)
=\sum_{n=-\infty}^\infty\int_0^\pi\ud\psi\, f\left(\sin[\psi]h\left[\frac{1}{\mathcal{T}}\left(n\pi+\frac{\pi}{2}+\psi\right)\right]\right) \\
&\approx\sum_{n=-\infty}^\infty\int_0^\pi\ud\psi\, f\left(\sin[\psi]h\left[\frac{n\pi}{\mathcal{T}}\right]\right)
\approx\mathcal{T}\int_{-\infty}^\infty\ud u\int_0^\pi\frac{\ud\psi}{\pi}f(\sin[\psi]h[u]) \;.
\end{split}
\ee
Assuming that ${\bf W}$ does not have any rapid oscillations on the scale of $1/\mathcal{T}$, which will be confirmed with the examples below, we can perform the $\psi$ integral independently of ${\bf W}$,
\be\label{LLF_int_2}
\ud\varphi{\bf M}_{L,C}^{\rm LCF}[\chi(\varphi)]\cdot{\bf W}(\varphi)\to
\ud u\left\{\mathcal{T}\int_0^\pi\frac{\ud\psi}{\pi}{\bf M}_{L,C}^{\rm LCF}(\sin[\psi]\chi_u[u])\right\}\cdot{\bf W}_u(u)
={\bf M}_{L,C}^{\rm LLF}(\chi_u[u])\cdot{\bf W}_u(u) \;,
\ee
where $\chi_u(u)=a_0kp_{\rm in}|h(u)|$ and ${\bf W}_u(u)={\bf W}(\varphi/\mathcal{T})$. We will drop the $u$-subscript below, as the meaning should hopefully be clear from the context. Thus,
\be\label{MCL_LLF}
\begin{split}
{\bf M}_C^{\rm LLF}&=-\frac{\mathcal{T}\alpha}{kp_{\rm in}}\left(
\left[\tilde{\text{Ai}}_1+\kappa\frac{\tilde{\text{Ai}}'}{\xi}\right]{\bf e}_0{\bf e}_0
+\left[(\kappa-1)\tilde{\text{Ai}}_1+\kappa\frac{\tilde{\text{Ai}}'}{\xi}\right]\hat{\bf k}\hat{\bf k}
+\left[\tilde{\text{Ai}}_1+2\frac{\tilde{\text{Ai}}'}{\xi}\right]{\bf 1}_\LCperp\right) \\
{\bf M}_L^{\rm LLF}&=\frac{\mathcal{T}\alpha}{kp_{\rm in}}
\left[\tilde{\text{Ai}}_1+\kappa\frac{\tilde{\text{Ai}}'}{\xi}\right]{\bf 1}_4 \;,
\end{split}
\ee
where $\tilde{\text{Ai}}_1$ and $\tilde{\text{Ai}}'$ are Airy functions averaged over one cycle
\be\label{cycle_averaged_Airy}
\begin{split}
\tilde{\text{Ai}}_1(\xi)&=\int_0^\pi\frac{\ud\psi}{\pi}\text{Ai}_1\left(\frac{\xi}{\sin^{2/3}\psi}\right)
=\frac{2}{\pi}\int_\xi^\infty\ud t\,\text{arccos}\bigg[\left[\frac{\xi}{t}\right]^{3/2}\bigg]\text{Ai}(t)\\
\tilde{\text{Ai}}'(\xi)&=\int_0^\pi\frac{\ud\psi}{\pi}\sin^{2/3}(\psi)\text{Ai}'\left(\frac{\xi}{\sin^{2/3}\psi}\right) 
\end{split}
\ee
and
\be
\xi=\left(\frac{r}{\chi(u)}\right)^{2/3}
\qquad
\chi(u)=a_0kp_{\rm in}|h(u)|
\qquad
\phi=\mathcal{T}u \;.
\ee

We show in Appendix~\ref{LCF limit of LMF} that the same result is obtained from the $a_0\gg1$ limit of the LMF approximation~\eqref{MCL_LMF}, i.e. the $\mathcal{T}\gg1$ and $a_0\gg1$ limits commute,
\be
\lim_{\mathcal{T}\gg1}{\bf M}_{C,L}^{\rm LCF}=\lim_{a_0\gg1}{\bf M}_{C,L}^{\rm LMF}={\bf M}_{C,L}^{\rm LLF} \;.
\ee

If we use LCF for~\eqref{a_field}, then we would integrate e.g.~\eqref{dM_resum_first} from $\phi=N\pi$ to $\phi=-N\pi$. But the number of time ($\phi$) steps increases linearly with $N$, so the code would be significantly slower for $N\gg1$ compared to $N\sim1$. In contrast, if we instead treat~\eqref{a_field} with LLF, then we integrate from $u=\pi$ to $u=-\pi$ with time steps that are determined by the shape of the envelope $h(u)$. This makes LLF much faster than LCF for $N\gg1$. In LLF we can use $\chi_{\rm in}$ and
\be
\text{effective expansion parameter/volume factor in LLF:}\qquad T=\mathcal{T}a_0\alpha
\ee
as independent parameters. For~\eqref{a_field} we can choose $\mathcal{T}=N$. Here both $a_0\gg1$ and $\mathcal{T}\gg1$ help to compensate for $\alpha\ll1$. This makes the LLF regime particularly relevant if one wants to see substantial radiation reaction. With LLF we have also reduced the number of independent parameter combinations,
\be
\begin{aligned}
\text{LGF}:& \qquad &P(\alpha,a_0,kp_{\rm in},\mathcal{T}) \qquad & \\
\text{LCF}:& \qquad &P(T,\chi_{\rm in},\mathcal{T}) \qquad &T=a_0\alpha \qquad \chi_{\rm in}=a_0kp_{\rm in} \\
\text{LMF}:& \qquad &P(T,a_0,kp_{\rm in}) \qquad &T=\mathcal{T}\alpha \\
\text{LLF}:& \qquad &P(T,\chi_{\rm in}) \qquad &T=\mathcal{T}a_0\alpha \\
\text{classical}:& \qquad &P(T) \qquad &T=\chi_{\rm in}\mathcal{T}a_0\alpha \;.
\end{aligned}
\ee
Both~\eqref{a_field} and~\eqref{a_field_LMF} give the same result within LLF, because the LLF approximation is the leading order in $1/\mathcal{T}\ll1$ and $h([\phi+\pi/2]/\mathcal{T})=h(u+\pi/(2\mathcal{T}))\approx h(u)$.

In Fig.~\ref{fig:ave_dev_ske_chi=05} we find that the LCF result converges surprisingly fast to the LLF result, at least for the example considered there. We already have a qualitative agreement for $N=1$, and for $N=2$ the curves are basically indistinguishable on the scale of the plots. Of course, for $N=1$ we do not really gain much speed when using LLF instead of LCF. The real advantage comes for $N\gg1$. In fact, after we have produced a plot of the LLF result with $T=Na_0\alpha$ on the $x$-axis, we do not need any additional computation for different $N$ values, because the LLF result only depends on $N$ via $T$.  

Since the Mueller matrices in~\eqref{MCL_LLF} are diagonal, there is no induced polarisation (Sokolov-Ternov effect), so an initially unpolarised electron will stay unpolarised. However, since the diagonal components are not all equal, there can be depolarisation, where an initially polarised electron becomes less polarised. Fig.~\ref{fig:LCF_vs_LLF_depolarisation} shows the depolarisation along the ${\bf B}$ direction, and we see that it can be sizeable. 

Moreover, although~\eqref{MCL_LLF} has been derived for locally monochromatic fields, the basic ideas underlying~\eqref{LLF_int_1} and~\eqref{LLF_int_2} can also be applied to locally bichromatic fields and, more generally, to fields with a repeated pattern. We therefore define LLF not as the combination of LCF and LMF, but rather as the combination of LCF and a locally-repeating-pattern approximation. Bichromatic fields are particularly interesting in this respect: they retain much of the simplicity of monochromatic fields, but, unlike monochromatic fields, can be tuned such that the off-diagonal components of the Mueller matrices remain nonzero, allowing for nonzero induced spin effects~\cite{Seipt:2019ddd,Chen:2019vly,Torgrimsson:2024xyo}. We leave an investigation of these effects to future work.

\section{Locally general fields}

\begin{figure}
    \centering
    \includegraphics[width=\linewidth]{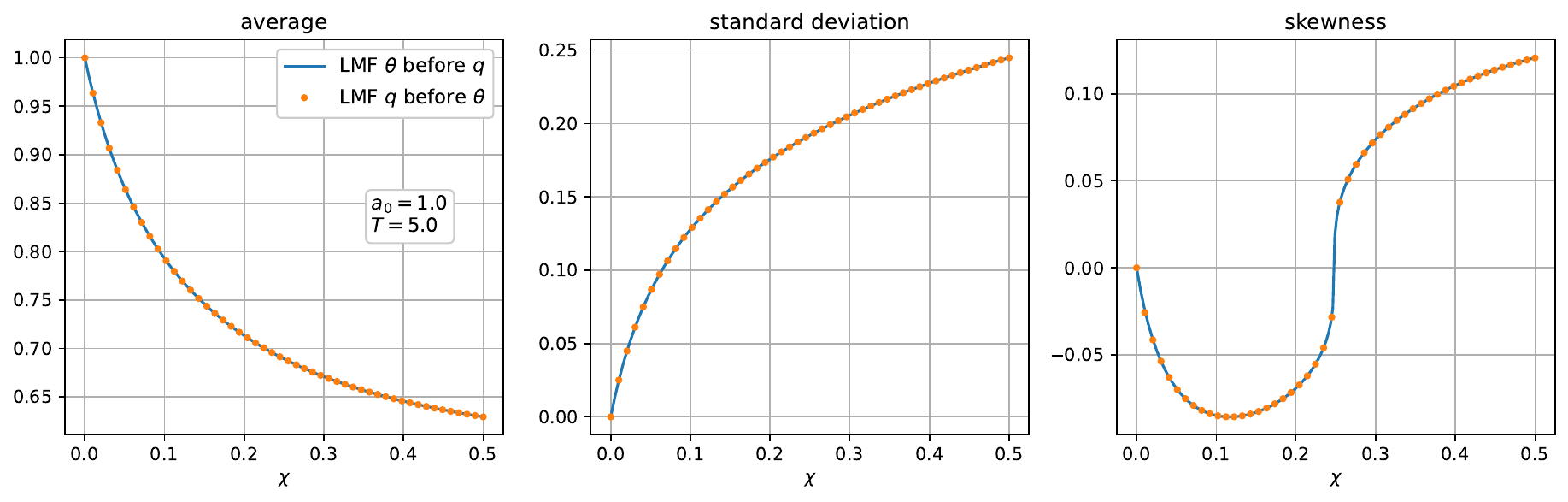}
    \caption{Moments for the field in~\eqref{a_field_LMF} in the LMF approximation, obtained by either performing the $\theta$ integral first, which is the standard approach, or performing the momentum integral first.}
    \label{fig:LMF_q_before_theta}
\end{figure}

\begin{figure}
    \centering
    \includegraphics[width=\linewidth]{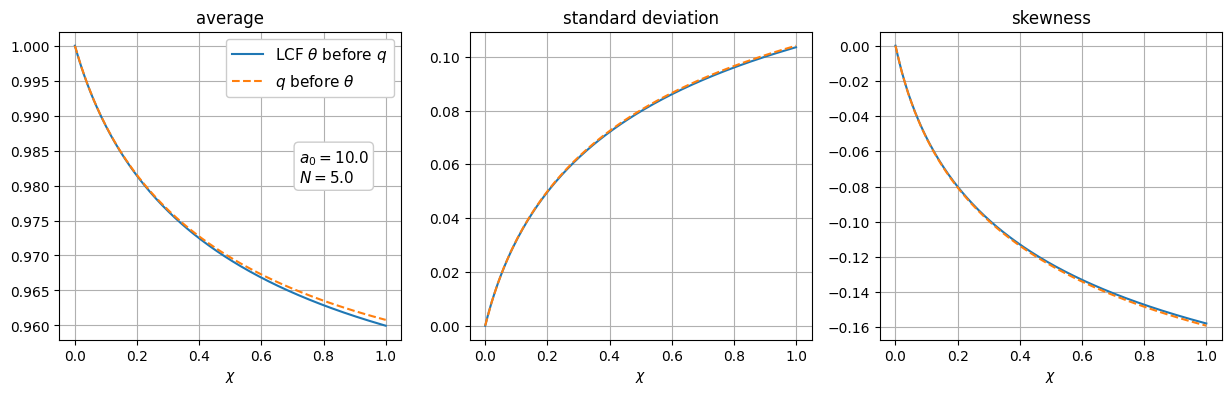}
    \caption{Moments for the field $a(\phi)=a_0\sin(\phi)\exp(-[\phi/N]^2)$ obtained with the LCF approximation, where ${\bf M}_{L,C}$ are expressed in terms of Airy functions and where the off-diagonal elements have been omitted, and in the LGF approximation, where the momentum integral is performed first.}
    \label{fig:LGF_q_before_theta}
\end{figure}

The LCF approximation expresses the Mueller matrices ${\bf M}_{L,C}$ in terms of Airy functions, while the LMF approximation expresses them in terms of generalized Bessel functions. Here we will present a new method that works when $a_0N$ is large enough to justify the incoherent-product approximation, but where $a_0$ is not large enough for LCF and where the field cannot be treated as locally monochromatic. Actually, this new approach can be useful even in the LMF regime, and the idea behind it was partly motivated by the following problem. While the generalizes Bessel functions can be conveniently computed in different ways, they have sharp peaks and step-function-like discontinuities, as can be seen in Fig.~\ref{fig:C_LMF_vs_LLF}, which can lead to numerical problems for the momentum integrals in the integrodifferential equations. We can partially deal with this problem by performing the momentum integral before the sum over harmonics as in~\eqref{q_int_before_n_sum}.
However, while the $B$ functions do not have step-function singularities, they can nevertheless oscillate rapidly, and we also see from Fig.~\ref{fig:C_LMF_vs_LLF} that the maximum $n$ required for convergence of the harmonic sums quickly becomes very large even for moderately large values of $a_0$. Despite these discontinuities and rapid oscillations in ${\bf M}_{L,C}$, we notice that the resulting moments, ${\bf W}(m,kp_{\rm in})$, are smooth and slowly varying functions of $kp_{\rm in}$. The reason is that the most rapid oscillations are washed away upon performing the momentum $q$ integral. In this section we will take this as motivation for performing this momentum integral before the lightfront time $\theta$ integral, i.e. taking one step further than~\eqref{q_int_before_n_sum},
\be
\int_0^1\ud q\dots\int\ud\theta\dots = \int\ud\theta\dots\int_0^1\ud q\dots \;.
\ee
We will now perform both the $q$ and the $\theta$ integrals numerically at each step in $\phi$. In other words, this approach does not rely on the ability to treat the field using some special functions (e.g. Airy or Bessel), and applies therefore to more general fields. 

The starting point is the general expressions for the Mueller matrices ${\bf M}_L$ and ${\bf M}_C$, which can be found in~\cite{Torgrimsson:2020gws,Torgrimsson:2024xyo} and which we summarize here for convenience,
\be\label{thetaInt}
{\bf M}_{C,L}(kp_{\rm in},q,\varphi)=\frac{i\alpha}{2\pi kp_{\rm in}}\int\frac{\ud\theta}{\theta}\exp\left\{\frac{ir}{2kp_{\rm in}}\theta M^2\right\}{\bf R}_{C,L} \;,
\ee 
where $\varphi=(\phi_2+\phi_1)/2$ and $\theta=\phi_2-\phi_1$, the pre-exponential factors give the dependence on the initial and final electron spins,
\be
{\bf R}_C=\begin{pmatrix}\langle\mathbb{R}^C\rangle & {\bf R}_1^C\\
{\bf R}_0^C & {\bf R}_{01}^C \end{pmatrix} 
\qquad
{\bf R}_L=\begin{pmatrix}\langle\mathbb{R}^L\rangle & {\bf R}_1^L\\
{\bf R}_0^L & {\bf R}_{01}^L \end{pmatrix}=\begin{pmatrix}-\langle\mathbb{R}^C\rangle &-{\bf R}_0^C\\-{\bf R}_0^C &-\langle\mathbb{R}^C\rangle{\bf 1}+{\bf R}_{01}^{\rm rot} \end{pmatrix} \;,
\ee
\be
\langle\mathbb{R}^C\rangle=\frac{\kappa}{2}\left[\frac{2ikp_{\rm in}}{r\theta}+1+D_1\right]-1
\to-\left(1+\frac{\kappa}{4}[{\bf a}(\phi_2)-{\bf a}(\phi_1)]^2\right) \;,
\ee
\be
{\bf R}_0^C=q\left\{{\bf 1}+\left[1+\frac{1}{s}\right]\hat{\bf k}\,{\bf X}\right\}\!\cdot\!{\bf V} 
\qquad
{\bf R}_1^C=\frac{q}{s}\left\{{\bf 1}+\left[1+s\right]\hat{\bf k}\,{\bf X}\right\}\!\cdot\!{\bf V} \;,
\ee
\be
{\bf R}_{01}^C=\frac{q}{s}\left[\hat{\bf k}\,{\bf X}-s{\bf X}\,\hat{\bf k}-\frac{q}{2}\hat{\bf k}\,\hat{\bf k}\right]
+\left[\frac{2ikp_{\rm in}}{r\theta}+D_1\right]\left[{\bf 1}_\LCperp+\frac{\kappa}{2}\hat{\bf k}\,\hat{\bf k}\right] \;,
\ee
\be
{\bf R}_{01}^{\rm rot}=\text{sign}(\theta)\left[\frac{q}{2}({\bf Y}\hat{\bf k}-\hat{\bf k}{\bf Y})-q\left[1+\frac{1}{s}\right]({\bf X}\!\cdot\!{\bf V}){\bm\sigma}_2\right] \;,
\ee
the field enters the prefactors via
\be
{\bf w}_1={\bf a}(\phi_1)-\langle{\bf a}\rangle_{21}
\qquad
{\bf w}_2={\bf a}(\phi_2)-\langle{\bf a}\rangle_{21} \;,
\ee
\be
D_1={\bf w}_1\cdot{\bf w}_2
\qquad
{\bf X}=\frac{1}{2}({\bf w}_2+{\bf w}_1)
\qquad
{\bf Y}={\bf w}_2-{\bf w}_1
\qquad
{\bf V}=\frac{1}{2}{\bm\sigma}_2\!\cdot\!({\bf w}_2-{\bf w}_1)  \;,
\ee
\be\label{vec_mat_3D}
{\bf a}=(a_1,a_2,0)
\qquad
\hat{\bf k}=(0,0,1)
\qquad
{\bm\sigma}_2=\begin{pmatrix}0&-i&0\\ i&0&0\\0&0&0\end{pmatrix}
\qquad
{\bf 1}_\LCperp={\bf 1}-\hat{\bf k}\hat{\bf k}=\begin{pmatrix}
    1&0&0\\0&1&0\\0&0&0
\end{pmatrix}
\ee
and the effective mass is given by
\be
M^2=1+\langle{\bf a}^2\rangle-\langle{\bf a}\rangle^2 
\qquad
\langle F\rangle=\frac{1}{\theta}\int_{\phi_1}^{\phi_2}\ud\phi\, F(\phi) \;.
\ee

As the focus here is on the method, we will for simplicity focus on the ${\bf e}_0\cdot{\bf M}_C\cdot{\bf e}_0$ component. This component can be expected to approximately decouple from the other components if the field oscillates in a symmetric way. If this is not the case, then the following ideas can be applied to the other components too.

As in~\cite{Dinu:2013hsd}, we can deal with the singularity at $\theta=0$ by subtracting
\be
0=\int_{-\infty}^\infty\frac{\ud\Theta}{\Theta}\exp\left(\frac{ir}{2kp}\Theta\right)
=\int_{-\infty}^\infty\ud\theta\frac{\Theta'(\theta)}{\Theta(\theta)}\exp\left(\frac{ir}{2kp}\Theta(\theta)\right)\;,
\ee
which vanishes because the integration contour goes above the pole. After this subtraction, we can deform the $\theta$ contour down to the real axis. To improve the convergence of the $\theta$ and $r=q/(1-q)$ integrals, we perform partial integration in $\theta$ and obtain
\be\label{M_LC_beyond}
M_C=-M_L=\frac{2\alpha}{\pi}\frac{1}{r}\int_0^\infty\ud\theta\cos\left(\frac{\Theta}{2kp}r\right)\partial_\theta\left\{\frac{1}{\theta\Theta'}-\frac{1}{\Theta}+\frac{\kappa}{4}\frac{1}{\theta\Theta'}\left[a\left(\phi+\frac{\theta}{2}\right)-a\left(\phi-\frac{\theta}{2}\right)\right]^2\right\} \;.
\ee
We have two nontrivial functions of $\phi$ and $\theta$:
\be\label{mu_and_Delta_a}
\mu(\phi,\theta)=\langle a_\LCperp^2\rangle-\langle a_\LCperp\rangle^2
\qquad
\Delta a=\frac{1}{\theta}\left[a\left(\phi+\frac{\theta}{2}\right)-a\left(\phi-\frac{\theta}{2}\right)\right] \;.
\ee
Both are finite at $\theta=0$, and in terms of them it is clear that the $\theta$ integrand is well behaved,
\be
M_1:=\partial_\theta\left(\frac{1}{\theta\Theta'}-\frac{1}{\Theta}\right) = -\partial_\theta\frac{\mu'}{(1+\mu)(1+\mu+\theta\mu')}
\qquad
M_\kappa:=\partial_\theta\frac{(a-a)^2}{\theta\Theta'}=\partial_\theta\frac{\theta\Delta a^2}{1+\mu+\theta\mu'} \;.
\ee

The usual approach would be to try to first perform the $\theta$ integral either in terms of some special functions (Airy for LCF or Bessel for LMF). We take it as almost part of the definition that there is no special function that works in general in the LGF regime. Given a particular field $a(\phi)$, we could pre-compute the $\theta$ integrals to make interpolation tables of ${\bf M}_{L,C}$ as functions of $\phi$ and $q$, and then use these interpolations when solving the integrodifferential equations. However, simply replacing the Bessel functions with some numerically computed ${\bf M}_{L,C}(\phi,q)$ would not solve the problem of rapidly varying, almost discontinuous functions.  
Here we will instead insert~\eqref{M_LC_beyond} into~\eqref{WmEq} (neglecting all but the ${\bf e}_0$ terms for simplicity) and perform the momentum integral first,
\be\label{WmEq_beyond}
\begin{split}
\partial_\phi W(kp_{\rm in})&=\int_0^1\ud q M_C\left[W(kp_{\rm in})
- (1-q)^mW([1-q]kp_{\rm in})\right] \\
&=\frac{2\alpha}{\pi}\int_0^\infty\ud\theta\left\{M_1(\phi,\theta)F_1\left(\phi,\frac{\Theta}{2kp}\right)+M_\kappa(\phi,\theta)F_\kappa\left(\phi,\frac{\Theta}{2kp}\right)\right\} \;,
\end{split}
\ee
where $F_1$ and $F_\kappa$ are a type of Fourier transform of $W(kp_{\rm in})$, 
\be\label{F_1_kappa_def}
(F_1(\phi,\Omega),F_\kappa(\phi,\Omega))=\int_0^\infty\frac{\ud r}{(1+r)^2}(1,\kappa)\frac{1}{r}\left[W(\phi,kp_{\rm in})
- \frac{1}{(1+r)^m}W\left(\phi,\frac{1}{1+r}kp_{\rm in}\right)\right]\cos(\Omega r) \;,
\ee
where $\kappa=1+r+1/(1+r)$.

We have traded an oscillating $\theta$ integral~\eqref{M_LC_beyond} for an oscillating momentum $r$ integral~\eqref{F_1_kappa_def}. The oscillations in~\eqref{F_1_kappa_def} has a constant frequency, which makes them simpler than the oscillations in~\eqref{M_LC_beyond}. But that is only a part of the motivation, because one could change integration variable in~\eqref{M_LC_beyond} from $\theta$ to $\Theta$, as in~\cite{Dinu:2013gaa}, which would lead to oscillations in $\Theta$ with constant frequency as well. Instead, the main motivation is that, after the $r$ integral has been performed, the $\theta$ integrand has become numerically simpler.

There are different ways of dealing with oscillating integrals of the form~\eqref{F_1_kappa_def}. We have found the double-exponential method~\cite{OOURA1999229,DE:2001} to be particularly efficient. For a non-oscillatory integral, the trick is to change to a new integration variable\footnote{$\Phi$ is unrelated to the lightfront-time variable $\phi$.}, $r=\Phi(t)$, such that the integrand decays very fast (double exponentially) at both $t\to-\infty$ and $t\to\infty$, which means that one can use the simple trapezoidal rule on the transformed integrand to reach exponential convergence as the grid size $h$ decreases. The change of variable is not unique and different choices can lead to similar improvements. We have chosen
\be\label{DE_def}
r=\Phi(t)=\exp(4\sinh[t]) 
\qquad
F(0)=\int_0^\infty\ud r\, f(r)=\int_{-\infty}^\infty\ud t\,\Phi'(t) f(\Phi[t])
\approx h\sum_{n=n_{\rm min}}^{n_{\rm max}}\Phi'(nh)f(\Phi[nh]) \;.
\ee
$-n_{\rm min}$ and $n_{\rm max}$ should be chosen large enough so that the sum has converged, e.g. $-n_{\rm min}=n_{\rm max}=\text{ceil}(2/h)$. For an oscillating integrand, the trick is to choose a $\tilde{\Phi}(t)$ so that the integrand decays fast as $t\to-\infty$, but where $r(t)$ approaches the zeros of $\cos(\Omega r)$ fast at large $t=nh$. One can again make different choices, e.g.
\be
r(t)=\frac{\pi}{h\Omega}\tilde{\Phi}\left(t-\frac{h}{2}\right)
\qquad
\tilde{\Phi}(t)=\frac{t}{1-\exp\left[-6\sinh(t)\right]}
\ee
so that
\be
F(\Omega)=\int_0^\infty\ud r\, f(r)\cos(\Omega r)\approx\sum_{n=n_{\rm min}}^{n_{\rm max}}\frac{\pi}{\Omega}\tilde{\Phi}'(nh)f(r[nh])\cos(\Omega r[nh]) \;.
\ee

We have also found that, after the $r$ integral has been performed, the $\theta$ integral can also be efficiently performed using the DE approach~\eqref{DE_def}. We have compared this with an approach where we computed the $\theta$ integral by evaluating the integrand $f(\theta)$ on a uniform grid, $\theta=0,1/N,2/N,\dots$, making a higher order polynomial interpolation of the data $(\theta_j,f_j)$, integrating each polynomial locally and adding them. This worked well for larger values of $kp_{\rm in}$, but made it challenging to maintain enough precision at small $kp_{\rm in}$. We could in principle deal with such a problem by dealing with $kp_{\rm in}\ll1$ using a higher-order $kp_{\rm in}\ll1$ expansion, e.g. as described in~\cite{Torgrimsson:2024xyo}. However, at least for the examples we considered here, the DE approach did not suffer from such a precision loss at $kp_{\rm in}\ll1$. Overall, we have found the DE method to be encouragingly efficient and stable.  

To test this new approach, we will first check that we can reproduce the results obtained with the LMF approach described in Sec.~\ref{LMF section}. For the example in Fig.~\ref{fig:LMF_q_before_theta} we have applied an LMF approximation to LGF, by which we mean that we replaced $\mu(\phi,\theta)$ and $\Delta a(\phi,\theta)$ in~\eqref{mu_and_Delta_a} with their $1/T\ll1$ expansions,
\be\label{mu_and_Delta_a_LMF}
\mu_{\rm LMF}=\frac{a^2(u)}{2}\left(1-\text{sinc}^2\frac{\theta}{2}+\left[\text{sinc}^2\frac{\theta}{2}-\text{sinc}\theta\right]\cos(2\mathcal{T}u)\right)
\qquad
\Delta a^2_{\rm LMF}=\frac{a^2(u)}{2}\text{sinc}^2\frac{\theta}{2}[1+\cos(2\mathcal{T}u)] \;,
\ee
where $u=\phi/\mathcal{T}=\mathcal{O}(1)$. This replacement is not part of the general LGF approach, but with it we can check that we obtain exactly the same results (up to numerical errors) as the LMF approach in Sec.~\ref{LMF section}. This is still a nontrivial check, because in contrast to Sec.~\ref{LMF section}, in the LMF-LGF approach we do not proceed to any generalized Bessel functions. We should, though, still remove the rapidly oscillating terms coming from factors of $\cos(2\mathcal{T}u)$, which can be done with a cycle-average as 
\be\label{selectNonOsc}
F[a(u),\cos(2\mathcal{T}u)]\to\frac{1}{\pi}\int_0^\pi\ud\varphi\,F[a(u),\cos(\varphi)] \;.
\ee
In Appendix~\ref{derivation of LMF MC} we performed the integral in~\eqref{selectNonOsc} analytically and ended up with the generalized Bessel functions. In the LGF approach, we do not obtain any Bessel functions. Instead we perform the integral in~\eqref{selectNonOsc} numerically. Since the integrand is periodic, this can be done efficiently with the trapezoidal method,
\be\label{selectNonOsc_trap}
F[a(u),\cos(2\mathcal{T}u)]\to\frac{1}{\pi}\int_0^\pi\ud\varphi\,F[a(u),\cos(\varphi)]\approx\frac{1}{N}\sum_n F\left[a,\frac{n\pi}{N}\right] \;.
\ee
While~\eqref{mu_and_Delta_a_LMF} only applies to a linearly polarized field with a single local frequency, $a(\phi)=a_0\sin\phi h(\phi/\mathcal{T})$, the idea to remove rapidly varying terms as in~\eqref{selectNonOsc_trap} works for more general fields, e.g. bichromatic fields. That is important, because the spin effects due to the off-diagonal components of the Mueller matrices average out for locally monochromatic fields, but bichromatic fields can be chosen so that those spin effects remain~\cite{Seipt:2019ddd,Chen:2019vly,Torgrimsson:2024xyo}. Thus, if one wants to see such spin effects, then one is motivated to go beyond the LMF approximation.
We leave this for future studies. Here we content ourselves with the example in Fig.~\ref{fig:LMF_q_before_theta}, which shows that we indeed obtain the same results with the LGF approach as with the LMF-Bessel approach. 

In Fig.~\ref{fig:LGF_q_before_theta} we compare the results obtained with LGF with the LCF results. In contrast to the example in Fig.~\ref{fig:LMF_q_before_theta}, the LGF results in Fig.~\ref{fig:LGF_q_before_theta} have been obtained without the replacement~\eqref{mu_and_Delta_a_LMF} or any other approximation. We have chosen an example with $a_0=10\gg1$ in order to check that the LGF results converge to the LCF approximation. However, the strongest motivation for future applications of LGF is to consider smaller $a_0$, for which one cannot use the LCF approximation. 

Finally, we emphasize that, even though the LGF is more general and involves performing additional integrals at each time ($\phi$) step when solving the integrodifferential equations, it is still very fast. After a couple of seconds for JAXs just-in-time compilation, the computation of all the LGF data for the three plots in Fig.~\ref{fig:LGF_q_before_theta} combined takes less than a second on a A100 GPU (which was accessed via Google Colab). For the data in Fig.~\ref{fig:LMF_q_before_theta}, the computation takes a couple of seconds. The reason that is somewhat slower could simply be due to the fact that it involves an additional integral for the cycle average~\eqref{selectNonOsc_trap}, which we did not use for Fig.~\ref{fig:LGF_q_before_theta}. But this is still roughly as fast as the Sec.~\ref{LMF section}. Moreover, the current implementation of these methods is probably not optimal, so one could expect further speed-ups.

A more practically important improvement would instead be to try to reduce the memory usage. Since the LGF approach described above involves several integrals at each time step, it naturally uses more GPU memory. For a laptop GPU one might therefore have to split the parallelization of e.g. the $kp_{\rm in}$ grid into multiple batches, which would slow down the code. And even on an A100, which has 80 GB in memory, one might have to perform scans over parameter regimes sequentially. For example, the results in Fig.~\ref{fig:LGF_q_before_theta} are for a single value of $a_0$ and $N$. With the LCF method, which requires much less memory, we can quickly obtain 2D results as in Fig.~\ref{fig:contour_05_ave_dev_ske} for many values of $a_0$. This suggests a strategy in which we start by quickly scanning the parameter space using LCF or LLF, and then, once we have found some particularly interesting parameter region, we can refine the results using the LGF approach.

\section{Conclusions}

In~\cite{Torgrimsson:2021wcj,Torgrimsson:2021zob,Torgrimsson:2022ndq,Torgrimsson:2023rqo,Torgrimsson:2024xyo} we derived integrodifferential equations that describe radiation reaction in general plane-wave backgrounds. However, we had not yet fully demonstrated that general plane waves could actually be dealt with in practice. We have done so here. 

We have shown how these equations can be solved very efficiently with methods that are tailored for GPU acceleration. The fastest approach is based on what we refer to as the locally-local-field (LLF) approximation, which combines the locally-constant-field approximation with a locally-repeating-pattern approximation. This LLF approximation is justified when both $a_0$ and the pulse length $\mathcal{T}$ are large, which is a regime that is also phenomenologically well motivated, since having both parameters large makes it much easier to reach large values of the effective coupling constant $\alpha a_0\mathcal{T}$, which is needed to obtain more radiation reaction and other higher-order effects.  

The LCF, LLF and the locally-monochromatic-field (LMF) approximations can all be expressed in terms of known special functions (Airy or Bessel functions). We have proposed another approach, which we refer to as the locally-general-field (LGF) approximation, which works for more general plane waves, assuming only that the combination $a_0\mathcal{T}$ is large enough for the incoherent product of $\mathcal{O}(\alpha)$ building blocks to give the dominant contribution to higher orders in $\alpha$. This is not a severe limitation, since if $a_0\mathcal{T}$ is not large then higher-order effects can generally be neglected anyway. Thanks to the structure of our integrodifferential equations, we have a momentum integral that we can perform before rather than after performing the light-front-time integrals. This allows us to wash away the most rapid oscillations before rather than after performing the light-front-time integrals, which we have found to be particularly useful for going beyond LCF and LMF.

\acknowledgements

G. T. is supported by Olle Engkvists Stiftelse, and thanks Tom Blackburn and Anton Ilderton for inspiring discussions.

\appendix

\section{Derivation of ${\bf M}_{C,L}^{\rm LMF}$}\label{derivation of LMF MC}

If we were only interested in probabilities to $\mathcal{O}(\alpha)$, then the expressions in~\eqref{thetaInt} for ${\bf M}_{L,C}$ would give exact results for any plane wave ${\bf a}(\phi)$ and in any regime. However, we are interested in regimes where higher orders are important, i.e. the electron emits more than one photon and more than one loop has to be taken into account. While the need to take higher orders into account makes the problem harder than a first-order calculation, these are also regimes where the dominant contribution to these higher orders comes from the incoherent products of the ${\bf M}_{L,C}$ matrices. One regime of interest is the LCF $a_0\gg1$ limit. LCF approximations of ${\bf M}_{L,C}$ can be found in~\cite{Torgrimsson:2020gws,Torgrimsson:2024xyo}. A second regime of interest is the long-pulse regime, $\mathcal{T}\gg1$. For example, if the field is given by
\be
{\bf a}(\phi)=a_0h\left(\frac{\phi}{\mathcal{T}}\right)[\sin(\phi){\bf e}_x+\cos(\phi){\bf e}_y] \;,
\ee
where $h(u)$ is some $\mathcal{O})(1)$ envelope function,
then, in the $\mathcal{T}\gg1$ limit, it can be treated as a locally-monochromatic field (LMF) with circular polarization. The corresponding leading-order approximations for ${\bf M}_{L,C}$ can be found in~\cite{Torgrimsson:2020gws}. 

Here we consider instead a linearly polarized field,
\be
{\bf a}(\phi)={\bf e}_x a_0\sin(\phi)h\left(\frac{\phi}{\mathcal{T}}\right) \;.
\ee

As usual, the first step in deriving an approximation of an integral is to figure out how to change integration variables so that one can expand the integrand before performing the integral. We can figure this out by inspecting the exponential part of the integrand. In the LCF regime, this change of variables involves rescaling $\theta\to\theta/a_0$ but not $\varphi$. In the LMF regime, we instead rescale $\varphi=\mathcal{T}u$ and then consider $u$ and $\theta$ as $\mathcal{O}(\mathcal{T}^0)$. This gives
\be
\begin{split}
\langle a_1\rangle&=\frac{1}{\theta}\int_{-\theta/2}^{\theta/2}\ud x\, a(\mathcal{T}u+x) \\
&=a_0\sin(\mathcal{T}u)\int\ud x\cos(x)h\left(u+\frac{x}{\mathcal{T}}\right)
+a_0\cos(\mathcal{T}u)\int\ud x\sin(x)h\left(u+\frac{x}{\mathcal{T}}\right) \\
&=a(u)\sin(\mathcal{T}u)\text{sinc}\left(\frac{\theta}{2}\right)+\mathcal{O}(1/\mathcal{T}) \;,
\end{split}
\ee
where $a(u)=a_0 h(u)$ can be thought of as a local value of $a_0$. Similarly,
\be
\langle a_1^2\rangle\approx\frac{a^2(u)}{2}[1-\cos(2\mathcal{T}u)\text{sinc}(\theta)] \;,
\ee
so the exponential part of the integrand becomes
\be\label{exp1}
\exp\left\{iR\left[\theta\left(1+\frac{a^2(u)}{2}\right)-\frac{a^2(u)}{2}\cos(2\mathcal{T}u)\sin(\theta)-\frac{4a^2(u)}{\theta}\sin^2(\mathcal{T}u)\sin^2\left(\frac{\theta}{2}\right)\right]\right\}
\qquad R=\frac{r}{2kp_{\rm in}} \;.
\ee

At this point, we have thrown away terms that are suppressed by powers of $1/\mathcal{T}$, but the rapidly varying $\cos(2\mathcal{T}u)$ terms give contributions that are even more suppressed, which we should therefore remove for consistency. This can be done by separating the Fourier expansion into a zero mode and oscillating terms as
\be
F[a(u),\cos(2\mathcal{T}u)]=\frac{1}{\pi}\int_0^\pi\ud\varphi\,F[a(u),\cos(\varphi)] + \text{``rapidly oscillating terms''} \;.
\ee
The oscillating terms give integrals of the form
\be
\int\ud u\,e^{in\mathcal{T}u}F[a(u)]=\left(\frac{i}{n\mathcal{T}}\right)^N\int\ud u\,e^{in\mathcal{T}u}\partial_u^N F[a(u)] \;,
\ee
where we have performed partial integration $N$ times. These terms are therefore more suppressed than the terms we have already thrown away (which are $\mathcal{O}(1/\mathcal{T})$. For consistency, we should therefore project onto the zero mode as in~\eqref{selectNonOsc}.
After this projection, we are left with the leading order in the $\mathcal{T}\gg1$ expansion, which take the form
\be
{\bf M}_{L,C}^{\rm LO}=\mathcal{T}\alpha\hat{\bf M}_{L,C}(u) \;,
\ee
where the factor of $\mathcal{T}$ comes from $\ud\varphi=\mathcal{T}\ud u$. Thus, a sufficiently large $\mathcal{T}$ can compensate for the factor of $\alpha$ to make higher orders in $\alpha$ non-negligible.  

In the prefactors we have terms that are linear in the field. They do not contribute to LO because they give terms of the form
\be
\sin(\mathcal{T}u)F[a(u),\cos(2\mathcal{T}u)]
\qquad
\cos(\mathcal{T}u)F[a(u),\cos(2\mathcal{T}u)] \;,
\ee
which do not contain any non-oscillating parts and hence vanish upon the zero-mode projection~\eqref{selectNonOsc}. For linearly polarized fields we also have ${\bf X}\cdot{\bf V}=0$, so several components of ${\bf M}_{L,C}$ vanish at LO,
\be
{\bf R}_0^C\to0
\qquad
{\bf R}_1^C\to0
\qquad
{\bf R}_{01}^{\rm rot}\to0 \;.
\ee
Thus, only $\langle\mathbb{R}^C\rangle$ and the diagonal components of ${\bf R}_{01}^C$ remain. ${\bf R}_{01}^C$ gives depolarization, i.e. if the electron is initially polarized, then it becomes less polarized after passing through the background. The corresponding results for circular polarization do have nonzero off-diagonal terms, and one would also expect nonzero off-diagonal terms for a linearly polarized bichromatic field~\cite{Seipt:2019ddd,Chen:2019vly,Torgrimsson:2024xyo}, if the two frequencies are chosen so that the linear terms do not vanish.

We have finished expanding in $\mathcal{T}\gg1$. $\mathcal{T}$ now only appears as a simple factor outside the $\theta$ integral. However, the $\theta$ integral would still be nontrivial to compute as it stands. We will instead express the $\theta$ integral in terms of sums of Bessel functions. A standard approach~\cite{Ritus:1985vta} for obtaining such Bessel sums is to use the Jacobi-Anger expansion,
\be\label{JA}
e^{ix\sin(\phi)}=\sum_{n=-\infty}^\infty e^{in\phi}J_n(x) \;.
\ee
However, having performed the transverse momentum integrals has led to a term in~\eqref{exp1} with an awkward $1/\theta$ factor. We deal with this term by inserting the following integral~\cite{Torgrimsson:2020gws}
\be
1=\frac{c_2}{\pi}\int\ud^2p\exp\left\{-c_2(p_1^2+p_2^2)-c_1p_1-\frac{c_1^2}{4c_2}\right\} \;,
\ee
where $c_1$ and $c_2$ are chosen so that the $1/\theta$ term cancels,
\be
c_1=-2i\sin(\mathcal{T}u)\sin\left(\frac{\theta}{2}\right)
\qquad
c_2=-\frac{i\theta}{4Ra^2(u)} \;.
\ee
The factor of $\theta$ in $c_2$ in the prefactor cancels the overall factor of $1/\theta$ in the prefactor in~\eqref{thetaInt}, which is the motivation for having two $p$ integrals rather than just one. The exponential becomes
\be\label{expBeforeJA}
\exp\left\{iR\left(1+\frac{a^2}{2}+\frac{p_1^2+p_2^2}{4R^2a^2}\right)\theta
+ip_1\left(\cos\left[\mathcal{T}u-\frac{\theta}{2}\right]-\cos\left[\mathcal{T}u+\frac{\theta}{2}\right]\right)
+\frac{iRa^2}{4}\left(\sin[2\mathcal{T}u-\theta]-\sin[2\mathcal{T}u+\theta]\right)\right\} 
\ee
and now we can use the Jacobi-Anger expansion. The four trig terms in~\eqref{expBeforeJA} give four Bessel sums~\eqref{JA}. However, the zero-mode projection~\eqref{selectNonOsc} gives a Kronecker delta that can be used to perform one of the sums. We change integration variables from $p_1=-p\cos\nu$ and $p_2=-p\sin\nu$ to $p$ and $\nu$. The $\theta$ integral gives a delta function which we use to perform the $p$ integral. In order to obtain formulas that we can directly compare with the literature, we make a shift $u\to u+\pi/(2\mathcal{T})$.  

We find
\be\label{A012}
i\int\frac{\ud\theta}{\theta} e^{iR\theta M^2}\to\int_0^{2\pi}\ud\nu\sum_{n=1}^\infty\theta(\rho)A_0^2
\qquad
i\int\frac{\ud\theta}{\theta}(a_1[\phi_2]-a_1[\phi_1])^2e^{iR\theta M^2}\to\int_0^{2\pi}\ud\nu\sum_{n=1}^\infty\theta(\rho) 2a^2(-A_1^2+A_0A_2) \;,
\ee
where $A_m(n,\alpha,\beta)$ is given by~\eqref{AmIntegral} or~\eqref{AmBessel}.
We have
\be
A_m(n,-\alpha,\beta)=(-1)^{m+n}A_m(n,\alpha,\beta) \;,
\ee
so we can reduce the integration interval for $\nu$ to $-\pi/2<\nu<\pi/2$. We finally find the results in~\eqref{MCL_LMF}.

\section{LCF limit of ${\bf M}_{C,L}^{\rm LMF}$}\label{LCF limit of LMF}

The $a_0\gg1$ limit of ${\bf M}_{C,L}^{\rm LMF}$ can be obtained as described in~\cite{Nikishov:1964zza,Ritus:1985vta} for the ${\bf e}_0{\bf e}_0$ component. One starts by performing the $\phi$ integral in~\eqref{AmIntegral} using the saddle-point method. Interestingly, in the expansion of the exponent around the saddle point, one has to keep not only the quadratic term but also the cubic term, since both terms contribute to the leading order. Thus, while the saddle-point method usually leads to Gaussian integrals, in this case the $\phi$ integrals instead give Airy functions. One finds~\cite{Nikishov:1964zza,Ritus:1985vta}   
\be\label{A012_LCF}
\begin{split}
\lim_{a_0\gg1}A_0^2&=\frac{4\times2^{2/3}\cos^2(\Lambda)}{a^2\sin^2(\psi)\xi}\text{Ai}^2(y) \\
\lim_{a_0\gg1}a^2(A_1^2-A_0A_2)&=\frac{8\times2^{1/3}}{a^2\sin^2(\psi)\xi^2}[\cos^2(\Lambda)y\text{Ai}^2(y)+\sin^2(\Lambda)\text{Ai}^{\prime2}(y)]
\end{split}
\ee
where $0<\psi<\pi$ is the real part of the saddle point for $\phi$, and the argument of the Airy functions depends on a $\chi$ value that is local in both $u$, which gives the local value of $a_0$ via the envelope function $a(u)=a_0 h(u)$, and in $\psi$, which gives a location on the single-cycle level,
\be
y=\frac{1+Y^2}{2^{2/3}}\xi
\qquad
\xi=\left(\frac{r}{\chi}\right)^{2/3}
\qquad
\chi(u,\psi)=a(u)kp_{\rm in}\sin\psi \;.
\ee
$\psi$ and $Y$ depend on the remaining summation/integration variables $n$ and $\nu$. Before performing any integral, $n-n_{\rm min}$ and $\nu$ are interpreted as cylindrical coordinates with $X$ and $Y$ as corresponding Cartesian coordinates
\be
\alpha=8\beta X
\qquad
n=2\beta\left(1+\frac{2}{a^2}+2Q^2\right) 
\qquad
Q\cos(\nu)=X
\qquad
Q=\sqrt{X^2+\frac{Y^2}{a^2}} \;.
\ee
We do not need the specific definition of $\Lambda$ in~\eqref{A012_LCF}. We only need to note that it scales as $\Lambda\sim a_0^3$, so we can neglect the rapidly oscillating parts as
\be
\cos^2(\Lambda),\; \sin^2(\Lambda) \to \frac{1}{2} \;.
\ee
In the $a_0\gg1$ limit one can write $\sum_n$ as an integral, and it turns out that only the $-1<X<1$ interval contributes to leading order and $X=\cos\psi$, so
\be
\sum_n\int_{-\pi}^\pi\frac{\ud\nu}{2\pi}\to\frac{4\beta}{\pi}\int\ud\nu\int_0^\infty\ud QQ\to\frac{4\beta}{\pi a}\int_{-\infty}^\infty\ud Y\int_{-1}^1\ud X=\frac{4\beta}{\pi a}\int_{-\infty}^\infty\ud Y\int_0^\pi\ud\psi\,\sin\psi \;.
\ee

By expressing the Airy functions as
\be
\{\text{Ai}^2(y),y\text{Ai}^2(y)+\text{Ai}^{\prime2}\}=\frac{1}{(2\pi)^2}\int_{-\infty}^\infty\ud t_1\ud t_2\{1,y-t_1t_2\}\exp\left(i\left[\frac{t_1^3}{3}+\frac{t_2^3}{3}+y(t_1+t_2)\right]\right) \;,
\ee
we are able to perform the $Y$ and $t=t_2-t_1$ integrals as they become Gaussian, while the integral over $T=(t_2+t_1)/2$ gives Airy functions. We find
\be
\lim_{a\gg1}C_0(a,\xi)=\tilde{\text{Ai}}_1(\xi)
\qquad
\lim_{a_0\gg1}C_1=-2\frac{\tilde{\text{Ai}}'(\xi)}{\xi} 
\qquad
\xi=\left(\frac{r}{\chi}\right)^{2/3}
\qquad
\chi(u)=akp_{\rm in} \;.
\ee
Thus, the $a_0\gg1$ limit of ${\bf M}_{L,C}^{\rm LMF}$ is equal to the $\mathcal{T}\gg1$ limit of ${\bf M}_{L,C}^{\rm LCF}$, given by~\eqref{MCL_LLF}.

\section{Numerical evaluation of ${\bf M}_{C,L}^{\rm LMF}$}\label{num eval of LMF}

While the generalized Bessel functions $A_m$ can be expressed as sums over ordinary Bessel functions~\eqref{AmBessel}, we can instead use the integral representation in~\eqref{AmIntegral}, which can be more convenient for a JAX-GPU implementation. We evaluate $B_0(n,q,a)$ and $B_1(n,q,a)$ in~\eqref{B0B1_0} on a grid and construct interpolation functions, $B_0^I(n,q,a)$ and $B_1^I(n,q,a)$, for faster evaluation. $B_0$ and $B_1$ depend on two continuous variables, $q$ and $a$, and a discrete variable, $n$. We interpolate in the $q$ and $a$ parameters for each $n$ separately, with $n=1,2,...n_{\rm max}$, where $n_{\rm max}$ is chosen so that $B_0$ and $B_1$ are negligible for $n>n_{\rm max}$. In the eventual applications of these interpolations, we have $B_0^I(n,q,a(u))$ and $B_1^I(n,q,a(u))$ with $a(u)=a_0 h(u)$ depending on the pulse shape $h(u)$. But when constructing $B_0^I(n,q,a)$ and $B_1^I(n,q,a)$, we treat $a$ as an independent parameter and choose a grid in $a$ from $a=0$ to some $a=a_{\rm max}$, where $a_{\rm max}$ is chosen in anticipation of the maximum value that $a=a_0 h(u)$ will take, which is $a_0$ if we normalize $h(u)$ so that $\text{max}(h)=1$. After the $B_0^I(n,q,a)$ and $B_1^I(n,q,a)$ have been constructed, we can use them for any (normalized) pulse shape $h(u)$.  

The photon momentum fraction $q$ enters only via
\be
R=\frac{r}{2kp_{\rm in}}=\frac{1}{2kp_{\rm in}}\left(\frac{1}{1-q}-1\right) \;.
\ee
In the integrodifferential equations we have integrals from $q=0$ to $q=1$, but due to the step function in $\sum_n\theta(\rho)...$ we have for each $n$ a shorter interval, $0<q<q_{\rm max}(n,a)$, as in~\eqref{Rmax}. Since $q_{\rm max}$ depends on $a$, we would need to work with non-rectangular grids if we worked directly with $(a,q)$ for the interpolation. We therefore change variable from $q$ to $b$, defined as
\be
q=1-\frac{1}{1+2kp_{\rm in}n(1-\mathcal{A}^2)b} 
\qquad
\mathcal{A}=\frac{a}{\sqrt{2}}\left[1+\left(\frac{a}{\sqrt{2}}\right)^2\right]^{-1/2} \;,
\ee
so that the interpolation grid becomes rectangular and with an $n$-independent size,
\be
0<a<a_0 \qquad 0<b<1 \;.
\ee
$a$ and $b$ enter $B_0$ and $B_1$ via
\be\label{Ab_param}
\alpha=2\sqrt{2}n\mathcal{A}\sqrt{b(1-b)}\cos\nu
\qquad
\beta=\frac{n}{2}\mathcal{A}^2b \;.
\ee

We can perform the integral in~\eqref{AmIntegral} using the trapezoidal rule. This is probably the simplest method one can imagine, but it has exponential convergence for periodic integrands~\cite{TrefethenWeideman2014}. Briefly, consider a function $f(\phi)$ that is $2\pi$ periodic, then the trapezoidal approximation $I_N$ of the integral $I$ is given by
\be
I=\int_0^{2\pi}\frac{\ud\phi}{2\pi}f(\phi)
\qquad
I_N=\frac{1}{N}\sum_{j=0}^{N-1}f(\phi_j) 
\qquad
\phi_j=\frac{2\pi j}{N} \;.
\ee
The error can be expressed in terms of the Fourier coefficients $f_k$ as~\cite{TrefethenWeideman2014}
\be
I_N-I=\sum_{m\ne0}f_{mN}
\qquad
f_k=\int_0^{2\pi}\frac{\ud\phi}{2\pi}f(\phi)e^{-i\phi k} \;,
\ee
so for $N\gg1$ the error is dominated by $f_{\pm N}$. If $f(\phi)$ is analytic in $-y<\text{Im}(\phi)<y$ and bounded there by $|f(\phi)|<M$, then one can shift the integration contour up or down in the complex plane to obtain $|I-I_N|<M e^{-yN}$. Thus, the trapezoidal approximation $I_N$ converges exponentially fast. 

For integrands such as~\eqref{AmIntegral}, which are entire, one could choose an arbitrary large $y$, but, because of Liouville's theorem, the bounding constant $M(y)$ has to grow for increasing $y$. The convergence is still at least exponential. One can obtain a more precise estimate by calculating $f_N$ with the saddle-point method. The Fourier coefficients of the integrand in~\eqref{AmIntegral} are simply $f_N=A_m(n+N,\alpha(n),\beta)$. Since $\alpha$ depends on $n$, this $N\gg1$ limit is different from the $n\gg1$ limit. To emphasize the difference we write $A_m(M,\alpha,\beta)$ where $M\gg1$ while $\alpha$ and $\beta$ are fixed. 

We mentioned above that in the $a_0\gg1$ limit one has to keep both the quadratic and the cubic terms in the expansion around the saddle point, which leads to Airy functions rather than Gaussian integrals~\cite{Nikishov:1964zza,Ritus:1985vta}. Now, in the $M\gg1$ limit with $\alpha$ and $\beta$ fixed, we find the more usual situation with Gaussian integrals. The saddle points $\phi_s$ are still determined by the same equation as in~\cite{Nikishov:1964zza,Ritus:1985vta},
\be\label{cosphi}
\cos\phi_s=\frac{\alpha}{8\beta}\pm i\sqrt{\frac{M}{4\beta}-\frac{1}{2}-\left(\frac{\alpha}{8\beta}\right)^2} \;,
\ee
but the expansion of the saddle point and the resulting integral is different. Because of the symmetry of the integrand in~\eqref{AmIntegral}, we can focus on saddle points with $0<\text{Re }\phi_s<\pi$. We can obtain an arbitrary number of orders using the following ansatz,
\be\label{phi_s_expansion}
\phi_s=\frac{\pi}{2}+i\epsilon\frac{1}{2}\ln\left(\frac{M}{\beta}\right)
+\frac{1}{\sqrt{M}}\sum_{m=0}^\infty\frac{x_m}{M^m}+\frac{i}{M}\sum_{m=0}^\infty\frac{y_m}{M^m} \;,
\ee
where $\epsilon=\pm1$ and $x_m$ and $y_m$ are to be determined by imposing~\eqref{cosphi}. Before we can expand the integrand in a power series in $1/\sqrt{M}$, we first have to rescale the shifted integration variable $\delta\phi_0=\phi-\phi_s$ so that the quadratic term is $\mathcal{O}(1)$, i.e.
\be
\exp(\mathcal{E}[\phi])=\exp\left(\mathcal{E}(\phi_s)+\frac{1}{2}\mathcal{E}''(\phi)\delta\phi^2+\dots\right)
\qquad
\frac{1}{2}\mathcal{E}''(\phi)\delta\phi^2=\mathcal{O}(1) 
\implies \delta\phi_0=\frac{\delta\phi}{\sqrt{M}} \;.
\ee
Substituting $\phi=\phi_s+\delta\phi/\sqrt{M}$ with $\phi_s$ given by~\eqref{phi_s_expansion} gives an integrand that can be expanded in powers of $1/\sqrt{M}$,
\be
A_m(M,\alpha,\beta)\to\text{Re}\frac{e^{\mathcal{E}(\phi_s)}}{\sqrt{M}}\left(i\sqrt{\frac{M}{\beta}}\right)^m\int_{-\infty}^\infty\ud\delta\phi\sum_{j=0}^\infty\sum_p\frac{c_{j,k}\delta\phi^p}{M^{j/2}}e^{-\delta\phi^2} \;.
\ee
All the $\delta\phi$ integrals are Gaussian. Using Mathematica or Sympy, it is straightforward to calculate at least the first couple of terms in this expansion. However, for our present purposes, the leading order suffices,
\be
A_0(M\gg1,\alpha,\beta)\approx\frac{1}{\sqrt{\pi M}}\exp\left(-\frac{M}{2}\left[\ln\left(\frac{M}{\beta}\right)-1\right]+\frac{\alpha^2}{16\beta}\right)\cos\left(\frac{\pi M}{2}-\frac{\alpha}{2}\sqrt{\frac{M}{\beta}}\right) \;,
\ee
which agrees with Eq.~(5.44) in~\cite{Loetstedt2008}. $A_1$ and $A_2$ have the same exponential scaling.

Returning now to the convergence of the trapezoidal rule. Since $A_m$ is real, we have $f_{-N}=f_N^*$, but $f_N$ is real, so the error of the trapezoidal rule is given by
\be\label{trap_error}
I_N-I\approx2f_N\sim\exp\left(-\frac{M}{2}\left[\ln\left(\frac{M}{\beta}\right)-1\right]+\frac{\alpha^2}{16\beta}\right)\Big|_{M=n+N} \;.
\ee
Thus, the trapezoidal rule converges even somewhat faster than exponentially.

Rather than a simple trial and error, we should choose $N$ by demanding that the exponential in~\eqref{trap_error} be small. We can simplify this condition significantly by replacing $\alpha$ and $\beta$ with the worst-case limits as (see~\eqref{Rmax} and~\eqref{Ab_param}) 
\be
\beta<\frac{n}{2}
\qquad
\frac{\alpha^2}{16\beta}=(1-b)n\cos^2\nu< n \;.
\ee
This gives a condition that may be stronger than necessary, but it becomes very simple and easy to implement,
\be
\exp\left(-\frac{N+n}{2}\left[\ln\left(2\left[\frac{N}{n}+1\right]\right)-1\right]+n\right)\ll1 
\qquad
\implies
N\gg2n \;.
\ee

\bibliography{bib}

@article{DiPiazza:2011tq,
    author = "Di Piazza, A. and Muller, C. and Hatsagortsyan, K. Z. and Keitel, C. H.",
    title = "{Extremely high-intensity laser interactions with fundamental quantum systems}",
    eprint = "1111.3886",
    archivePrefix = "arXiv",
    primaryClass = "hep-ph",
    doi = "10.1103/RevModPhys.84.1177",
    journal = "Rev. Mod. Phys.",
    volume = "84",
    pages = "1177",
    year = "2012"
}

@article{Gonoskov:2021hwf,
    author = "Gonoskov, A. and Blackburn, T. G. and Marklund, M. and Bulanov, S. S.",
    title = "{Charged particle motion and radiation in strong electromagnetic fields}",
    eprint = "2107.02161",
    archivePrefix = "arXiv",
    primaryClass = "physics.plasm-ph",
    doi = "10.1103/RevModPhys.94.045001",
    journal = "Rev. Mod. Phys.",
    volume = "94",
    number = "4",
    pages = "045001",
    year = "2022"
}

@article{Fedotov:2022ely,
    author = "Fedotov, A. and Ilderton, A. and Karbstein, F. and King, B. and Seipt, D. and Taya, H. and Torgrimsson, G.",
    title = "{Advances in QED with intense background fields}",
    eprint = "2203.00019",
    archivePrefix = "arXiv",
    primaryClass = "hep-ph",
    reportNumber = "RIKEN-iTHEMS-Report-22",
    doi = "10.1016/j.physrep.2023.01.003",
    journal = "Phys. Rept.",
    volume = "1010",
    pages = "1--138",
    year = "2023"
}

@article{Dinu:2019pau,
    author = "Dinu, Victor and Torgrimsson, Greger",
    title = "{Approximating higher-order nonlinear QED processes with first-order building blocks}",
    eprint = "1912.11015",
    archivePrefix = "arXiv",
    primaryClass = "hep-ph",
    doi = "10.1103/PhysRevD.102.016018",
    journal = "Phys. Rev. D",
    volume = "102",
    number = "1",
    pages = "016018",
    year = "2020"
}

@article{Torgrimsson:2020gws,
    author = "Torgrimsson, Greger",
    title = "{Loops and polarization in strong-field QED}",
    eprint = "2012.12701",
    archivePrefix = "arXiv",
    primaryClass = "hep-ph",
    doi = "10.1088/1367-2630/abf274",
    journal = "New J. Phys.",
    volume = "23",
    number = "6",
    pages = "065001",
    year = "2021"
}

@article{Torgrimsson:2021wcj,
    author = "Torgrimsson, Greger",
    title = "{Resummation of Quantum Radiation Reaction in Plane Waves}",
    eprint = "2102.11346",
    archivePrefix = "arXiv",
    primaryClass = "hep-ph",
    doi = "10.1103/PhysRevLett.127.111602",
    journal = "Phys. Rev. Lett.",
    volume = "127",
    number = "11",
    pages = "111602",
    year = "2021"
}

@article{Torgrimsson:2021zob,
    author = "Torgrimsson, Greger",
    title = "{Resummation of quantum radiation reaction and induced polarization}",
    eprint = "2105.02220",
    archivePrefix = "arXiv",
    primaryClass = "hep-ph",
    doi = "10.1103/PhysRevD.104.056016",
    journal = "Phys. Rev. D",
    volume = "104",
    number = "5",
    pages = "056016",
    year = "2021"
}

@article{Torgrimsson:2022ndq,
    author = "Torgrimsson, Greger",
    title = "{Resummation of the {\ensuremath{\alpha}} expansion for nonlinear pair production by an electron in a strong electromagnetic field}",
    eprint = "2207.05031",
    archivePrefix = "arXiv",
    primaryClass = "hep-ph",
    doi = "10.1103/PhysRevD.107.016019",
    journal = "Phys. Rev. D",
    volume = "107",
    number = "1",
    pages = "016019",
    year = "2023"
}

@article{Torgrimsson:2023rqo,
    author = "Torgrimsson, Greger",
    title = "{Quantum radiation reaction spectrum of electrons in plane waves}",
    eprint = "2310.09863",
    archivePrefix = "arXiv",
    primaryClass = "hep-ph",
    doi = "10.1103/PhysRevD.109.076030",
    journal = "Phys. Rev. D",
    volume = "109",
    number = "7",
    pages = "076030",
    year = "2024"
}

@article{Torgrimsson:2024xyo,
    author = "Torgrimsson, Greger",
    title = "{Quantum radiation reaction: Analytical approximations and obtaining the spectrum from moments}",
    eprint = "2404.04152",
    archivePrefix = "arXiv",
    primaryClass = "hep-ph",
    doi = "10.1103/PhysRevD.110.076012",
    journal = "Phys. Rev. D",
    volume = "110",
    number = "7",
    pages = "076012",
    year = "2024"
}

@software{jax2018github,
  author = {James Bradbury and Roy Frostig and Peter Hawkins and Matthew James Johnson and Yash Katariya and Chris Leary and Dougal Maclaurin and George Necula and Adam Paszke and Jake Vander{P}las and Skye Wanderman-{M}ilne and Qiao Zhang},
  title = {{JAX}: composable transformations of {P}ython+{N}um{P}y programs},
  url = {http://github.com/jax-ml/jax},
  version = {0.3.13},
  year = {2018},
}

@phdthesis{kidger2021on,
    title={{O}n {N}eural {D}ifferential {E}quations},
    author={Patrick Kidger},
    year={2021},
    school={University of Oxford},
}

@article{Reiss:1962nhe,
    author = "Reiss, Howard R.",
    title = "{Absorption of Light by Light}",
    doi = "10.1063/1.1703787",
    journal = "J. Math. Phys.",
    volume = "3",
    number = "1",
    pages = "59",
    year = "1962"
}

@article{Nikishov:1964zza,
    author = "Nikishov, A. I. and Ritus, V. I.",
    title = "{Quantum Processes in the Field of a Plane Electromagnetic Wave and in a Constant Field. I}",
    journal = "Sov. Phys. JETP",
    volume = "19",
    pages = "529--541",
    year = "1964"
}

@article{Ritus:1985vta,
    author = "Ritus, V. I.",
    title = "{Quantum effects of the interaction of elementary particles with an intense electromagnetic field}",
    doi = "10.1007/BF01120220",
    journal = "J. Russ. Laser Res.",
    volume = "6",
    pages = "497--617",
    year = "1985"
}

@ARTICLE{2009PhRvE..79b6707L,
       author = {{L{\"o}tstedt}, Erik and {Jentschura}, Ulrich D.},
        title = "{Recursive algorithm for arrays of generalized Bessel functions: Numerical access to Dirac-Volkov solutions}",
      journal = {\pre},
         year = 2009,
        month = feb,
       volume = {79},
       number = {2},
          eid = {026707},
        pages = {026707},
          doi = {10.1103/PhysRevE.79.026707},
archivePrefix = {arXiv},
       eprint = {0902.1099},
 primaryClass = {physics.comp-ph},
       adsurl = {https://ui.adsabs.harvard.edu/abs/2009PhRvE..79b6707L}
}

@article{TrefethenWeideman2014,
  author  = {Trefethen, Lloyd N. and Weideman, J. A. C.},
  title   = {The Exponentially Convergent Trapezoidal Rule},
  journal = {SIAM Review},
  volume  = {56},
  number  = {3},
  pages   = {385--458},
  year    = {2014},
  doi     = {10.1137/130932132}
}

@phdthesis{Loetstedt2008,
  author      = {L{\"o}tstedt, Erik},
  title       = {Laser-assisted second-order relativistic QED processes:
                 Bremsstrahlung and pair creation modified by a strong
                 electromagnetic wave field},
  school      = {Ruperto-Carola University of Heidelberg},
  year        = {2008},
  address     = {Heidelberg, Germany}
}

@article{Basar:2021gyi,
    author = "Basar, Gokce and Dunne, Gerald V. and Yin, Zelong",
    title = "{Uniformizing Lee-Yang singularities}",
    eprint = "2112.14269",
    archivePrefix = "arXiv",
    primaryClass = "hep-th",
    doi = "10.1103/PhysRevD.105.105002",
    journal = "Phys. Rev. D",
    volume = "105",
    number = "10",
    pages = "105002",
    year = "2022"
}

@article{OOURA1999229,
title = {A robust double exponential formula for Fourier-type integrals},
journal = {Journal of Computational and Applied Mathematics},
volume = {112},
number = {1},
pages = {229-241},
year = {1999},
issn = {0377-0427},
doi = {https://doi.org/10.1016/S0377-0427(99)00223-X},
url = {https://www.sciencedirect.com/science/article/pii/S037704279900223X},
author = {Takuya Ooura and Masatake Mori},
}

@article{DE:2001,
    author = {Masatake Mori and Masaaki Sugihara},
    title = "{The double-exponential transformation in numerical analysis}",
    journal = "Journal of Computational and Applied Mathematics",
    year = "2001",
    volume = "127",
    pages = "287"
}

@article{Dinu:2013hsd,
    author = "Dinu, Victor",
    title = "{Exact final state integrals for strong field QED}",
    eprint = "1302.1513",
    archivePrefix = "arXiv",
    primaryClass = "hep-ph",
    doi = "10.1103/PhysRevA.87.052101",
    journal = "Phys. Rev. A",
    volume = "87",
    number = "5",
    pages = "052101",
    year = "2013"
}

@article{Dinu:2013gaa,
    author = "Dinu, Victor and Heinzl, Tom and Ilderton, Anton and Marklund, Mattias and Torgrimsson, Greger",
    title = "{Vacuum refractive indices and helicity flip in strong-field QED}",
    eprint = "1312.6419",
    archivePrefix = "arXiv",
    primaryClass = "hep-ph",
    doi = "10.1103/PhysRevD.89.125003",
    journal = "Phys. Rev. D",
    volume = "89",
    number = "12",
    pages = "125003",
    year = "2014"
}

@article{piazza2008exact,
  title={Exact solution of the Landau-Lifshitz equation in a plane wave},
  author={Piazza, A Di},
  journal={Letters in Mathematical Physics},
  volume={83},
  number={3},
  pages={305--313},
  year={2008},
  publisher={Springer}
}

@article{Narozhnyi:1996qf,
    author = "Narozhnyi, N. B. and Fofanov, M. S.",
    title = "{Photon emission by an electron in a collision with a short focused laser pulse}",
    journal = "J. Exp. Theor. Phys.",
    volume = "83",
    pages = "14--23",
    year = "1996"
}

@article{Seipt:2010ya,
    author = "Seipt, D. and Kampfer, B.",
    title = "{Non-Linear Compton Scattering of Ultrashort and Ultraintense Laser Pulses}",
    eprint = "1010.3301",
    archivePrefix = "arXiv",
    primaryClass = "hep-ph",
    doi = "10.1103/PhysRevA.83.022101",
    journal = "Phys. Rev. A",
    volume = "83",
    pages = "022101",
    year = "2011"
}

@article{Krajewska:2012eb,
    author = "Krajewska, K. and Kaminski, J. Z.",
    title = "{Breit-Wheeler Process in Intense Short Laser Pulses}",
    eprint = "1209.2394",
    archivePrefix = "arXiv",
    primaryClass = "hep-ph",
    doi = "10.1103/PhysRevA.86.052104",
    journal = "Phys. Rev. A",
    volume = "86",
    pages = "052104",
    year = "2012"
}

@article{Heinzl:2020ynb,
    author = "Heinzl, T. and King, B. and Macleod, A. J.",
    title = "{The locally monochromatic approximation to QED in intense laser fields}",
    eprint = "2004.13035",
    archivePrefix = "arXiv",
    primaryClass = "hep-ph",
    doi = "10.1103/PhysRevA.102.063110",
    journal = "Phys. Rev. A",
    volume = "102",
    pages = "063110",
    year = "2020"
}

@article{Seipt:2019ddd,
    author = "Seipt, Daniel and Del Sorbo, Dario and Ridgers, Christopher P. and Thomas, Alec G. R.",
    title = "{Ultrafast polarization of an electron beam in an intense bichromatic laser field}",
    eprint = "1904.12037",
    archivePrefix = "arXiv",
    primaryClass = "physics.plasm-ph",
    doi = "10.1103/PhysRevA.100.061402",
    journal = "Phys. Rev. A",
    volume = "100",
    number = "6",
    pages = "061402",
    year = "2019"
}

@article{Chen:2019vly,
    author = "Chen, Yue-Yue and He, Pei-Lun and Shaisultanov, Rashid and Hatsagortsyan, Karen Z. and Keitel, Christoph H.",
    title = "{Polarized positron beams via intense two-color laser pulses}",
    eprint = "1904.04110",
    archivePrefix = "arXiv",
    primaryClass = "physics.plasm-ph",
    doi = "10.1103/PhysRevLett.123.174801",
    journal = "Phys. Rev. Lett.",
    volume = "123",
    pages = "174801",
    year = "2019"
}

@article{Shen:1972gy,
    author = "Shen, C. S. and White, D.",
    title = "{Energy straggling and radiation reaction for magnetic bremsstrahlung}",
    doi = "10.1103/PhysRevLett.28.455",
    journal = "Phys. Rev. Lett.",
    volume = "28",
    pages = "455--459",
    year = "1972"
}

@article{Sokolov:2010am,
    author = "Sokolov, Igor V. and Naumova, Natalia M. and Nees, John A. and Mourou, Gerard A.",
    title = "{Pair Creation in QED-Strong Pulsed Laser Fields Interacting with Electron Beams}",
    eprint = "1009.0703",
    archivePrefix = "arXiv",
    primaryClass = "physics.plasm-ph",
    doi = "10.1103/PhysRevLett.105.195005",
    journal = "Phys. Rev. Lett.",
    volume = "105",
    pages = "195005",
    year = "2010"
}

@article{Elkina:2010up,
    author = "Elkina, N. V. and Fedotov, A. M. and Kostyukov, I. Yu. and Legkov, M. V. and Narozhny, N. B. and Nerush, E. N. and Ruhl, H.",
    title = "{QED cascades induced by circularly polarized laser fields}",
    eprint = "1010.4528",
    archivePrefix = "arXiv",
    primaryClass = "hep-ph",
    doi = "10.1103/PhysRevSTAB.14.054401",
    journal = "Phys. Rev. ST Accel. Beams",
    volume = "14",
    pages = "054401",
    year = "2011"
}

@article{Neitz:2013qba,
    author = "Neitz, N. and Di Piazza, A.",
    title = "{Stochasticity Effects in Quantum Radiation Reaction}",
    eprint = "1301.5524",
    archivePrefix = "arXiv",
    primaryClass = "physics.plasm-ph",
    doi = "10.1103/PhysRevLett.111.054802",
    journal = "Phys. Rev. Lett.",
    volume = "111",
    number = "5",
    pages = "054802",
    year = "2013"
}

@article{Neitz:2014hla,
    author = "Neitz, Norman and Di Piazza, Antonino",
    title = "{Electron-beam dynamics in a strong laser field including quantum radiation reaction}",
    eprint = "1403.2450",
    archivePrefix = "arXiv",
    primaryClass = "hep-ph",
    doi = "10.1103/PhysRevA.90.022102",
    journal = "Phys. Rev. A",
    volume = "90",
    number = "2",
    pages = "022102",
    year = "2014"
}

@article{Ridgers:2017nmd,
    author = "Ridgers, C. P. and others",
    title = "{Signatures of quantum effects on radiation reaction in laser{\textendash}electron-beam collisions}",
    doi = "10.1017/S0022377817000642",
    journal = "J. Plasma Phys.",
    volume = "83",
    number = "5",
    pages = "715830502",
    year = "2017"
}

@article{Niel:2018aii,
    author = "Niel, F. and Riconda, C. and Amiranoff, F. and Duclous, R. and Grech, M.",
    title = "{From quantum to classical modeling of radiation reaction: A focus on stochasticity effects}",
    doi = "10.1103/PhysRevE.97.043209",
    journal = "Phys. Rev. E",
    volume = "97",
    number = "4",
    pages = "043209",
    year = "2018"
}

@article{Seipt:2023bcw,
    author = "Seipt, Daniel and Thomas, Alec G. R.",
    title = "{Kinetic theory for spin-polarized relativistic plasmas}",
    eprint = "2307.02114",
    archivePrefix = "arXiv",
    primaryClass = "physics.plasm-ph",
    doi = "10.1063/5.0165836",
    journal = "Phys. Plasmas",
    volume = "30",
    number = "9",
    pages = "093102",
    year = "2023"
}

@article{Blackburn:2023dey,
    author = "Blackburn, T. G.",
    title = "{Analytical solutions for quantum radiation reaction in high-intensity lasers}",
    eprint = "2312.03592",
    archivePrefix = "arXiv",
    primaryClass = "physics.plasm-ph",
    doi = "10.1103/PhysRevA.109.022234",
    journal = "Phys. Rev. A",
    volume = "109",
    number = "2",
    pages = "022234",
    year = "2024"
}

@article{Shekhanov:2026mdd,
    author = "Shekhanov, S. and Chen, Z. and Ridgers, C. and Bulanov, S. V.",
    title = "{Relativistic Kinetic Theory in Plane-Wave Backgrounds}",
    eprint = "2612.11842",
    archivePrefix = "arXiv",
    primaryClass = "physics.plasm-ph",
    month = "12",
    year = "2026"
}

@article{Baier:1988dp,
    author = "Baier, V. N. and Katkov, V. M. and Strakhovenko, V. M.",
    title = "{Quantum Radiation Theory in Inhomogeneous External Fields}",
    reportNumber = "IYF-88-168",
    doi = "10.1016/0550-3213(89)90334-9",
    journal = "Nucl. Phys. B",
    volume = "328",
    pages = "387--405",
    year = "1989"
}

@article{Chen:1988ec,
    author = "Chen, Pisin and Yokoya, Kaoru",
    title = "{Field Gradient Effect in Quantum Beamstrahlung}",
    reportNumber = "SLAC-PUB-4597",
    doi = "10.1103/PhysRevLett.61.1101",
    journal = "Phys. Rev. Lett.",
    volume = "61",
    pages = "1101",
    year = "1988",
    note = "[Erratum: Phys.Rev.Lett. 62, 1213 (1989)]"
}

@article{Dinu:2017uoj,
    author = "Dinu, Victor and Torgrimsson, Greger",
    title = "{Trident pair production in plane waves: Coherence, exchange, and spacetime inhomogeneity}",
    eprint = "1711.04344",
    archivePrefix = "arXiv",
    primaryClass = "hep-ph",
    doi = "10.1103/PhysRevD.97.036021",
    journal = "Phys. Rev. D",
    volume = "97",
    number = "3",
    pages = "036021",
    year = "2018"
}

@article{Ilderton:2018nws,
    author = "Ilderton, A. and King, B. and Seipt, D.",
    title = "{Extended locally constant field approximation for nonlinear Compton scattering}",
    eprint = "1808.10339",
    archivePrefix = "arXiv",
    primaryClass = "hep-ph",
    doi = "10.1103/PhysRevA.99.042121",
    journal = "Phys. Rev. A",
    volume = "99",
    number = "4",
    pages = "042121",
    year = "2019"
}

@article{DiPiazza:2018bfu,
    author = "Di Piazza, A. and Tamburini, M. and Meuren, S. and Keitel, C. H.",
    title = "{Improved local-constant-field approximation for strong-field QED codes}",
    eprint = "1811.05834",
    archivePrefix = "arXiv",
    primaryClass = "hep-ph",
    doi = "10.1103/PhysRevA.99.022125",
    journal = "Phys. Rev. A",
    volume = "99",
    number = "2",
    pages = "022125",
    year = "2019"
}

@misc{GTGitHub,
  author       = {Torgrimsson, Greger},
  title        = {{Radiation reaction}},
  howpublished = {\url{https://github.com/Greger-Torgrimsson/Radiation-reaction}},
  note         = {GitHub repository}
}
\end{document}